\documentclass[lettersize,journal]{IEEEtran}
\usepackage{amsfonts, amsmath, amsthm, amssymb}

\usepackage{algorithm}
\usepackage{algorithmic}
\usepackage{array}
\usepackage{subcaption}
\usepackage{textcomp}
\usepackage{stfloats}
\usepackage{url}
\usepackage{verbatim}
\usepackage{graphicx}
\usepackage{balance}
\usepackage{cite}
\usepackage{epsfig}
\usepackage{physics}
\usepackage{hyperref}
\usepackage{xcolor}
\usepackage{bbm}
\usepackage{multirow}
\usepackage{makecell}
\usepackage{booktabs}

\DeclareMathOperator*{\argmax}{arg\,max}
\DeclareMathOperator*{\argmin}{arg\,min}

\newtheorem{definition}{Definition}
\newtheorem{example}{Example}

\newtheorem{theorem}{Theorem}
\newtheorem{corollary}[theorem]{Corollary}

\newtheorem{proposition}[theorem]{Proposition}

\newtheorem{assumption}{Assumption}

\begin{document}
\title{Computationally Efficient Optimal Mechanism Design for Locally Private Parametric Estimation

\author{
    Sun-Moon~Yoon,~\IEEEmembership{Graduate Student Member,~IEEE,}
    Ji-Ho~Jung,
    and Si-Hyeon~Lee,~\IEEEmembership{Senior Member,~IEEE}
}%

\thanks{
    S.-M. Yoon, J.-H. Jung, and S.-H. Lee are with the School of Electrical Engineering, Korea Advanced Institute of Science and Technology (KAIST), Daejeon, South Korea (e-mail: ysm4078@kaist.ac.kr, mkll321@kaist.ac.kr, \mbox{sihyeon@kaist.ac.kr}). (Corresponding author: Si-Hyeon Lee)
}
\thanks{
This work has been submitted to the IEEE for possible publication.
Copyright may be transferred without notice, after which this version may no longer be accessible.
}
}

\maketitle
\begin{abstract}
For scalar parametric estimation under sequentially interactive local differential privacy (LDP), attaining optimal asymptotic precision requires designing privacy mechanisms that maximize private Fisher information.
Although prior work has established the theoretical attainability of this precision, its practical realization remains challenging due to costly or model-specific quantizer constructions and the exponential size of the resulting staircase linear program.
Existing structural characterizations of optimal mechanisms do not fully resolve these computational challenges.
In this paper, we establish a general and computationally efficient approach to optimal mechanism design by exploiting the structure of the scalar score.
We first show that the optimal private Fisher information depends only on the score distribution and that, at every privacy level, it suffices to consider score-threshold randomized response (STRR), which partitions the score into intervals and applies randomized response to the interval label.
This characterization enables systematic quantization across models and reduces mechanism design to an interval partitioning problem.
Exploiting this structure, we augment a polynomial-time dynamic program on finite score grids with a certified stopping rule for selecting the number of intervals and derive a computable bound on the information loss due to score quantization.
We further show that an STRR-based two-stage estimation procedure attains the optimal asymptotic precision under suitable conditions when the parameter is unknown.
Numerical results demonstrate substantial computational savings and favorable finite-sample estimation performance.
\end{abstract}

\section{Introduction}
\IEEEPARstart{S}{tatistical} inference provides a foundation for learning from data and quantifying the uncertainty of the resulting conclusions~\cite{reid2015some}.
A fundamental objective of statistical estimation is to characterize the best attainable accuracy and develop procedures that achieve it~\cite{reid2015some,lehmann1998theory}.
When observations contain sensitive personal data, however, privacy requirements may restrict direct access to them.
Local differential privacy (LDP) formalizes such requirements in settings~\cite{kasiviswanathan2011can,duchi2013local,dwork2014algorithmic} where each user privatizes their observation before releasing it.
Since privatization limits the information available for estimation~\cite{duchi2013local,duchi2018minimax}, attaining optimal estimation accuracy under LDP requires a privacy mechanism that retains task-relevant information and an estimator that efficiently utilizes it.

Research on locally private estimation has largely been driven by the statistical task of interest.
One extensively studied task is discrete distribution and frequency estimation, which aims to recover the probabilities of a discrete distribution or the empirical frequencies of categorical observations from privatized data~\cite{duchi2013local,erlingsson2014rappor,kairouz2016discrete,wang2017locally,ye2018optimal,acharya2019hadamard,nam2024acheiving,ye2019optimal,park2024exactly,nam2024optimal,yoon2026fundamental}.
Duchi~\emph{et al.} developed a general minimax framework for locally private estimation and characterized the minimax risk for discrete distribution estimation up to constant factors~\cite{duchi2013local}.
Subsequent studies determined the exact asymptotic minimax constant~\cite{ye2019optimal,park2024exactly} and characterized the asymptotic minimax risk under communication constraints~\cite{nam2024optimal} and utility-optimized LDP~\cite{yoon2026fundamental}.
Another extensively studied task is mean estimation, which aims to recover the population or empirical mean of numerical observations~\cite{duchi2018minimax,wang2019collecting,bhowmick2018protection,chen2023breaking,asi2022optimal}.
Duchi~\emph{et al.} established minimax rates for population mean estimation with bounded observations~\cite{duchi2018minimax}, while Asi~\emph{et al.} established exact finite-sample minimax optimality for empirical mean estimation of unit vectors within a class of unbiased noninteractive protocols~\cite{asi2022optimal}.
In contrast to estimation over broad classes of distributions or datasets, parametric estimation exploits a specified statistical model to estimate its unknown finite-dimensional parameter.
Locally private parametric estimation has been studied both in general settings~\cite{barnes2020fisher,duchi2024right,steinberger2024efficiency,amorino2025factorization,amorino2026role} and for specific models, notably Gaussian mean estimation~\cite{gaboardi2019locally,joseph2019locally,barnes2020fisher,kalinin2025efficient}.

In this paper, we focus on attaining optimal asymptotic precision for scalar parametric models under sequentially interactive $\epsilon$-LDP protocols, in which each user's privacy mechanism may depend on earlier releases.
The optimal asymptotic precision, defined as the reciprocal of the smallest asymptotic variance attainable by a regular estimator, equals the Fisher information per observation in the nonprivate setting under standard regularity conditions~\cite{van1998asymptotic}.
Steinberger~\cite{steinberger2024efficiency} showed that, under suitable regularity conditions, the corresponding precision under sequentially interactive LDP equals the supremum, over single-user $\epsilon$-LDP mechanisms, of the Fisher information in a user's release (\emph{private Fisher information}).
Thus, attaining optimal asymptotic precision requires an information-maximizing privacy mechanism and an asymptotically efficient estimator for the privatized model.
Steinberger also established attainability through a two-stage procedure that selects the second-stage mechanism by quantizing the observation space and solving a staircase linear program~\cite{kairouz2016extremal} at a consistent private preliminary estimate.
However, the general construction of consistent quantizers is computationally demanding, while simpler constructions require model-specific analysis to establish consistency.
Moreover, the exponential size of the explicit linear program makes optimization on fine grids computationally prohibitive.
A related line of work investigates the structure of optimal privacy mechanisms for parametric estimation. 
Amorino and Gloter extended the staircase characterization of Kairouz~\emph{et al.}~\cite{kairouz2016extremal} to continuous input domains and characterized the supremum of private Fisher information using extremal mechanisms~\cite{amorino2025factorization}.
Their subsequent work examined the role of symmetry across privacy regimes and developed a tractable class of asymmetric mechanisms~\cite{amorino2026role}.
However, the general staircase representation still permits arbitrary measurable subsets of the input space as level sets, and these results do not provide a general computationally efficient algorithm for maximizing private Fisher information at arbitrary privacy levels.
A promising clue to a simpler mechanism structure comes from Gaussian mean estimation.
For $X\sim\mathcal N(\theta,1)$, Kalinin and Steinberger~\cite[Theorem~1]{kalinin2025efficient} showed that the sign mechanism, which applies binary randomized response~\cite{warner1965randomized} to the sign of the score $X-\theta$, maximizes private Fisher information whenever $\epsilon\leq 1.04$.
This result suggests that the structure of the scalar score may be exploited to substantially simplify optimal mechanism design. 
The sign mechanism can be viewed as a special case of a broader class of mechanisms that partition a scalar quantity into intervals and apply randomized response to the interval label.
Such mechanisms are known to be optimal at every privacy level in label-private regression under certain losses~\cite{ghazi2023regression} and finite-alphabet binary hypothesis testing with $f$-divergence objectives~\cite{ghazi2026sort}.
The common interval structure underlying these results suggests a potential route to computationally efficient mechanism design.
The question is whether restricting attention to such a structure in the score space preserves optimality for general scalar parametric models at every privacy level.

We answer this question affirmatively by showing that optimal mechanism design can be restricted to the score space without loss of private Fisher information.
Moreover, \emph{score-threshold randomized response} (STRR), which applies randomized response to the label of a score interval, preserves the supremum of private Fisher information at every privacy level.
This characterization enables systematic quantization across scalar parametric models and exact polynomial-time optimization on finite score grids, providing the basis for a computationally tractable two-stage procedure that attains the optimal asymptotic precision under suitable conditions.

Our contributions are summarized as follows.

\begin{itemize}
    \item \textbf{Optimal mechanism structure.}
    We show that restricting attention to STRR mechanisms preserves the supremum of private Fisher information for general scalar parametric models at every privacy level, and identify a range of privacy levels in which binary STRR is optimal.

    \item \textbf{Attainment of optimal asymptotic precision.}
    Building on Steinberger's two-stage framework~\cite{steinberger2024efficiency}, we develop an STRR-based estimation procedure that attains the optimal asymptotic precision under suitable conditions when the parameter is unknown, without requiring model-specific consistent quantizer constructions.

    \item \textbf{Efficient mechanism design.}
    We develop an efficient algorithm that computes an optimal STRR mechanism on an $M$-cell score grid in $O(M^3)$ worst-case time, given the cell statistics.
    The algorithm adapts the ordered-partition recursion used in~\cite{ghazi2023regression,ghazi2026sort} to the private Fisher information objective and incorporates a certified stopping rule for the search over output alphabet sizes.     
    We also derive a computable upper bound on the information loss due to score quantization.

    \item \textbf{Numerical validation.}
    We demonstrate the computational advantages of STRR-based mechanism design and evaluate its approximation accuracy and finite-sample estimation performance through numerical experiments on Gaussian mean and generalized normal shape estimation.
\end{itemize}
The remainder of this paper is organized as follows.
Sections~\ref{sec:preliminaries} and~\ref{sec:problem_formulation} present the preliminaries and problem formulation, respectively.
Section~\ref{sec:strr_optimality_two_stage} establishes the optimality of STRR and develops a two-stage estimation procedure.
Section~\ref{sec:grid-computation} presents the finite-grid optimization algorithm and approximation guarantees.
Section~\ref{sec:application} presents applications and numerical results.
Section~\ref{sec:conclusion} concludes the paper.

\subsection{Notation}

We write $\mathbb N:=\{1,2,\dots\}$ and $[m]:=\{1,\dots,m\}$ for $m\in\mathbb N$.
The indicator of an event $A$ is denoted by $\mathbbm{1}\{A\}$, and $\mathcal B(\mathbb R)$ denotes the Borel $\sigma$-field on $\mathbb R$.
For a measure $\nu$, $L^2(\nu)$ denotes the space of square-integrable measurable functions, with norm $\|f\|_{L^2(\nu)}:=(\int |f|^2d\nu)^{1/2}$.
For a finite signed measure $\nu$ and a measurable map $f$, let $f_\#\nu$ denote the pushforward of $\nu$ under $f$, so that $[f_\#\nu](B)=\nu(f^{-1}(B))$.
For a Markov kernel $Q$, let $Q\nu$ denote the signed measure defined by $[Q\nu](B)=\int Q(B\mid x)\,\nu(dx)$.
Composition with a measurable map $f$ is written as $Q\circ f$, with $(Q\circ f)(B\mid z):=Q(B\mid f(z))$.

We denote expectations under $P_\theta$ and the joint law $P_\theta(dx)Q(dy\mid x)$ by $\mathbb E_\theta$ and $\mathbb E_{\theta,Q}$, respectively.
A dot denotes differentiation with respect to the scalar parameter; for example, $\dot P_\theta$ is the finite signed measure satisfying $\dot P_\theta(B)=\frac{d}{d\theta}P_\theta(B)$ for every measurable set $B$.

\section{Preliminaries}
\label{sec:preliminaries}

\subsection{Statistical Model and Asymptotic Precision}
\label{sec:local_information}

We first briefly review the classical theory of asymptotic efficiency~\cite{van1998asymptotic} for nonprivate parametric estimation.
This theory formalizes the notion of \emph{efficient estimation} as the sample size tends to infinity.

Consider a scalar parametric model $\mathcal P:=\{P_\theta:\theta\in\Theta\}$ on a standard Borel space $(\mathcal X,\mathcal F)$, where $\Theta\subseteq\mathbb R$ is open.
For a rigorous asymptotic analysis, we impose the following regularity condition on the model $\mathcal P$.

\begin{assumption}
\label{ass:dqm}
The model $\mathcal P$ is dominated by a common $\sigma$-finite measure $\mu$, with densities $p_\theta=dP_\theta/d\mu$, and is \textbf{differentiable in quadratic mean (DQM)} at every $\theta\in\Theta$.
Specifically, for each $\theta$, there exists a measurable score $s_\theta\in L^2(P_\theta)$ such that
\begin{equation}
    \left\|
        \sqrt{p_{\theta+h}}-\sqrt{p_\theta}
        -\frac{h}{2}s_\theta\sqrt{p_\theta}
    \right\|_{L^2(\mu)}
    =o(|h|),
    \label{eq:dqm}
\end{equation}
as $h\to0$.
\end{assumption}

For $X\sim P_\theta$, DQM implies that the score has mean zero, and its second moment defines the finite
\textbf{Fisher information}:
\begin{equation}
    \mathbb E_\theta[s_\theta(X)]=0,
    \qquad
    I_\theta(\mathcal P)
    :=\mathbb E_\theta[s_\theta(X)^2]<\infty.
    \label{eq:raw_score_fi}
\end{equation}
The first-order derivative of the model at $\theta$ is the finite signed measure $\dot P_\theta$ satisfying $d\dot P_\theta=s_\theta dP_\theta$.

Consider an i.i.d. sample $X^n=(X_1,\dots,X_n)$ from $P_\theta$, and fix $\theta\in\Theta$ with $I_\theta(\mathcal P)>0$.
A sequence of measurable estimators $\widehat\theta_n=\widehat\theta_n(X^n)$ is \textbf{consistent} at $\theta$ if
\begin{equation}
    \widehat\theta_n\xrightarrow{P}\theta,
    \label{eq:estimator_consistency}
\end{equation}
under $P_\theta^{\otimes n}$ as $n\to\infty$.

To compare asymptotic precision, we use the following notion of regularity: the sequence of estimators $\widehat\theta_n$ is \textbf{regular} at $\theta$ if there exists a probability law $L_\theta$ such that
\begin{equation}
    \sqrt{n}\left(\widehat\theta_n-\theta-\frac{h}{\sqrt{n}}\right)\xrightarrow{d}L_\theta,
    \label{eq:regular_estimator}
\end{equation}
under $P_{\theta+h/\sqrt{n}}^{\otimes n}$, for every fixed $h\in\mathbb R$.
Thus, after centering at the corresponding true parameter, the normalized estimation error has a limiting law that does not depend on the local perturbation $h$.
When finite, $\operatorname{Var}(L_\theta)$ is called the \textbf{asymptotic variance}, and if it is also positive, its reciprocal is called the \textbf{asymptotic precision}.

The classical convolution theorem gives $\operatorname{Var}(L_\theta)\ge [I_\theta(\mathcal P)]^{-1}$ for every regular estimator sequence with finite asymptotic variance~\cite[Theorems~7.2 and~8.8]{van1998asymptotic}.
Accordingly, a regular estimator sequence with limiting law $\mathcal N(0,[I_\theta(\mathcal P)]^{-1})$ is called \textbf{asymptotically efficient} and attains the \textbf{optimal asymptotic precision}.

Under Assumption~\ref{ass:dqm} and the additional regularity conditions in~\cite[Theorem~5.39]{van1998asymptotic}, any consistent sequence of \textbf{maximum likelihood estimators (MLEs)} $\widehat\theta_n^{\mathrm{MLE}}$ is regular and asymptotically efficient at $\theta$.
In particular,
\begin{equation}
    \sqrt n\left(
        \widehat\theta_n^{\mathrm{MLE}}-\theta
    \right)
    \xrightarrow{d}
    \mathcal N\left(
        0,[I_\theta(\mathcal P)]^{-1}
    \right),
    \label{eq:nonprivate_mle_efficiency}
\end{equation}
under $P_\theta^{\otimes n}$.

\subsection{Local Differential Privacy and Private Fisher Information}
\label{sec:private_information}
We introduce the definition of local differential privacy~\cite{dwork2014algorithmic,kasiviswanathan2011can,duchi2013local} and derive the Fisher information of the privatized model.

\begin{definition}[Local differential privacy]
\label{def:ldp}
For $\epsilon>0$, a Markov kernel $Q$ from $(\mathcal X,\mathcal F)$ to $(\mathcal Y,\mathcal G)$ is $\epsilon$-\textbf{locally differentially private}, or $\epsilon$-LDP, if
\begin{equation}
    Q(B\mid x)\le e^\epsilon Q(B\mid x'),
    \label{eq:ldp_def}
\end{equation}
for every $x,x'\in\mathcal X$ and every $B\in\mathcal G$.
\end{definition}

We refer to a Markov kernel satisfying Definition~\ref{def:ldp} as an $\epsilon$-LDP mechanism, or simply a privacy mechanism.
For a fixed measurable output space $(\mathcal Y,\mathcal G)$, let $\mathcal Q_\epsilon(\mathcal X\to\mathcal Y)$ denote the class of all $\epsilon$-LDP mechanisms from $\mathcal X$ to $\mathcal Y$.
We use $\mathcal Q_\epsilon(\mathcal X)$ for the class obtained by allowing arbitrary measurable output spaces. 
Throughout the paper, we fix a privacy level $\epsilon>0$.

For a fixed mechanism $Q\in\mathcal Q_\epsilon(\mathcal X\to\mathcal Y)$, let $X\sim P_\theta$ and $Y\sim Q(\cdot\mid X)$. 
The release has law $QP_\theta$, and the resulting privatized model, with $Q$ held fixed as $\theta$ varies, is $Q\mathcal P:=\{QP_\theta:\theta\in\Theta\}$.
By~\cite[Lemma~3.1]{steinberger2024efficiency}, Assumption~\ref{ass:dqm} implies that $Q\mathcal P$ remains DQM.
Its score satisfies
\begin{equation}
    t_{\theta,Q}(Y)
    =
    \frac{d(Q\dot P_\theta)}{d(QP_\theta)}(Y)
    =
    \mathbb E_{\theta,Q}[s_\theta(X)\mid Y]
    \quad\text{a.s.}
    \label{eq:private_score}
\end{equation}
The \textbf{private Fisher information} is therefore
\begin{equation}
    I_\theta(Q\mathcal P)
    :=
    \mathbb E_{\theta,Q}
    [t_{\theta,Q}(Y)^2]\le I_\theta(\mathcal P),
    \label{eq:private_fi}
\end{equation}
where the inequality follows from conditional Jensen's inequality.
In particular, the private Fisher information is determined by the pair $(QP_\theta,Q\dot P_\theta)$.

\section{Problem Formulation}
\label{sec:problem_formulation}

\subsection{Locally Private Parametric Estimation}
\label{sec:private_experiment}

We consider a locally private parametric estimation problem with $n\in\mathbb N$ users and one server.
Each user $i\in[n]$ observes a private sample $X_i\in\mathcal X$.
The samples are i.i.d. with $X_i\sim P_\theta$, where $\mathcal P$ is the parametric model introduced in Section~\ref{sec:local_information} and $\theta\in\Theta$ is unknown.

Each user applies a privacy mechanism to their sample and sends the resulting release to the server.
We allow sequential interaction, in which each user's mechanism may depend on the preceding releases~\cite{duchi2013local,steinberger2024efficiency}.
The following definition formalizes such protocols under the $\epsilon$-LDP requirement.

\begin{definition}[Sequentially interactive LDP protocol]
\label{def:sequential_interaction}
A \textbf{sequentially interactive} $\epsilon$-LDP protocol $\Pi_n:=(Q_1,\dots,Q_n)$ generates the users' releases sequentially according to
\begin{equation}
    Y_i\sim Q_i(\cdot\mid X_i,Y^{i-1}),
    \qquad i\in[n],
    \label{eq:sequential_release}
\end{equation}
where $Y^{i-1}:=(Y_1,\dots,Y_{i-1})$ denotes the preceding releases and $Y^0$ denotes the empty history.
For each $i$, $Q_i$ is a Markov kernel from $\mathcal X\times\prod_{j<i}\mathcal Y_j$ to a measurable output space $(\mathcal Y_i,\mathcal G_i)$ and satisfies
\begin{equation}
    Q_i(\cdot\mid\cdot,y^{i-1})
    \in\mathcal Q_\epsilon(\mathcal X\to\mathcal Y_i),
    \label{eq:conditional_ldp}
\end{equation}
for every fixed history $y^{i-1}\in\prod_{j<i}\mathcal Y_j$.

In the special case where each user's mechanism does not depend on the preceding releases, the protocol is called \textbf{noninteractive}: each user independently generates $Y_i\sim Q_i(\cdot\mid X_i)$.
\end{definition}

\begin{figure}[!t]
    \centering
    \begin{subfigure}{0.85\linewidth}
        \centering
        \includegraphics[width=\linewidth]
        {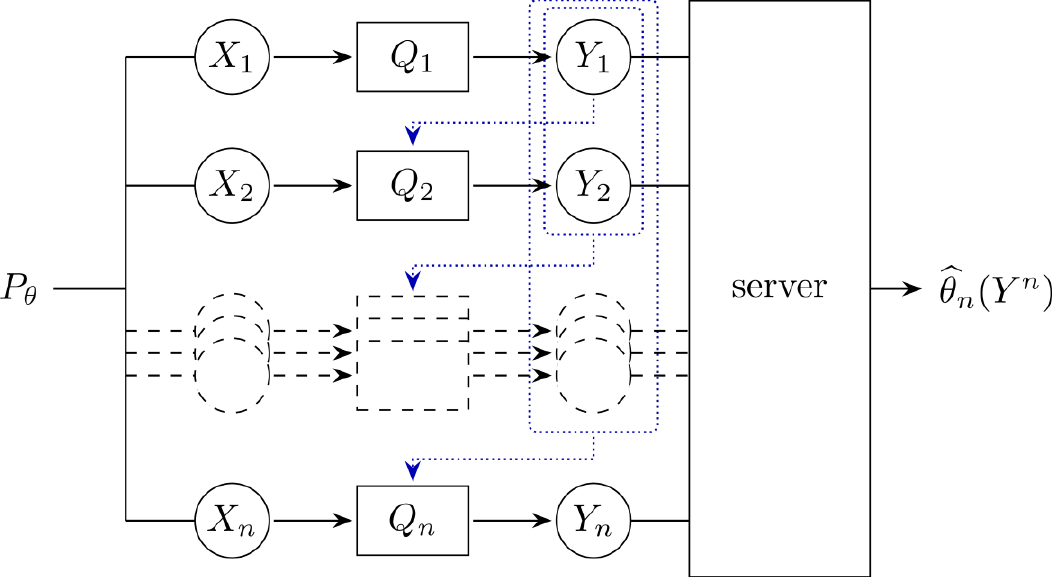}
        \caption{Sequentially interactive protocol.}
        \label{fig:sequential_system_model}
    \end{subfigure}
    \par\vspace{0.5em}
    \begin{subfigure}{0.85\linewidth}
        \centering
        \includegraphics[width=\linewidth]
        {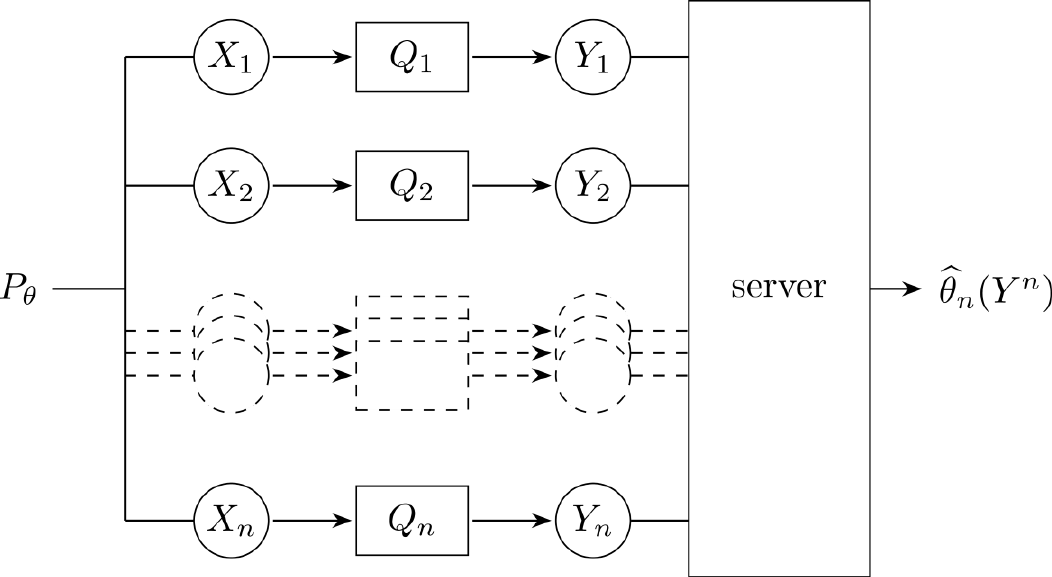}
        \caption{Noninteractive protocol.}
        \label{fig:noninteractive_system_model}
    \end{subfigure}
    \caption{Locally private parametric estimation system.}
    \label{fig:system_model}
\end{figure}

Together with the sample distribution $P_\theta^{\otimes n}$, the protocol $\Pi_n$ induces a joint distribution $R_{n,\theta}$ of the releases $Y^n:=(Y_1,\dots,Y_n)$.
The server estimates $\theta$ from these releases using a measurable estimator $\widehat\theta_n(Y^n)$, without observing the users' samples directly.
Fig.~\ref{fig:system_model} illustrates the resulting system under sequentially interactive and noninteractive protocols.

For each $n$, the pair $(\Pi_n,\widehat\theta_n)$ specifies a private estimation procedure. 
Since the protocol determines the privatized experiment available for estimation, asymptotic efficiency under LDP is a property of the protocol and the estimator jointly, rather than of the estimator alone.

\subsection{Private Efficiency and Mechanism Design}
\label{sec:pointwise_mechanism_design}
Steinberger~\cite{steinberger2024efficiency} established the asymptotic efficiency bound for regular parametric estimation under sequentially interactive $\epsilon$-LDP protocols in terms of the \textbf{optimal private Fisher information}
\begin{equation}
    I_{\epsilon,\theta}^{*}(\mathcal P)
    :=
    \sup_{Q\in\mathcal Q_\epsilon(\mathcal X)}
    I_\theta(Q\mathcal P).
    \label{eq:pointwise_private_fi}
\end{equation}

Under the conditions of Steinberger's private convolution theorem~\cite[Theorem~3.5 and Section~3.3]{steinberger2024efficiency}, and assuming $I_{\epsilon,\theta}^{*}(\mathcal P)>0$, the Gaussian law
\begin{equation}
    \mathcal N\left(
        0,
        [I_{\epsilon,\theta}^{*}(\mathcal P)]^{-1}
    \right)
    \label{eq:private_efficiency_limit}
\end{equation}
provides an asymptotic efficiency bound for regular estimators under sequentially interactive $\epsilon$-LDP protocols. 
Accordingly, a sequence of private estimation procedures $\{(\Pi_n,\widehat\theta_n)\}_{n\in\mathbb N}$ is \textbf{asymptotically efficient under $\epsilon$-LDP} at $\theta$, attaining the \textbf{optimal asymptotic precision}, if $\{\widehat\theta_n\}_{n\in\mathbb N}$ is regular at $\theta$ under $\{\Pi_n\}_{n\in\mathbb N}$ and its limiting distribution equals \eqref{eq:private_efficiency_limit}.

\begin{figure}[!t]
    \centering
    \includegraphics[width=0.85\linewidth]{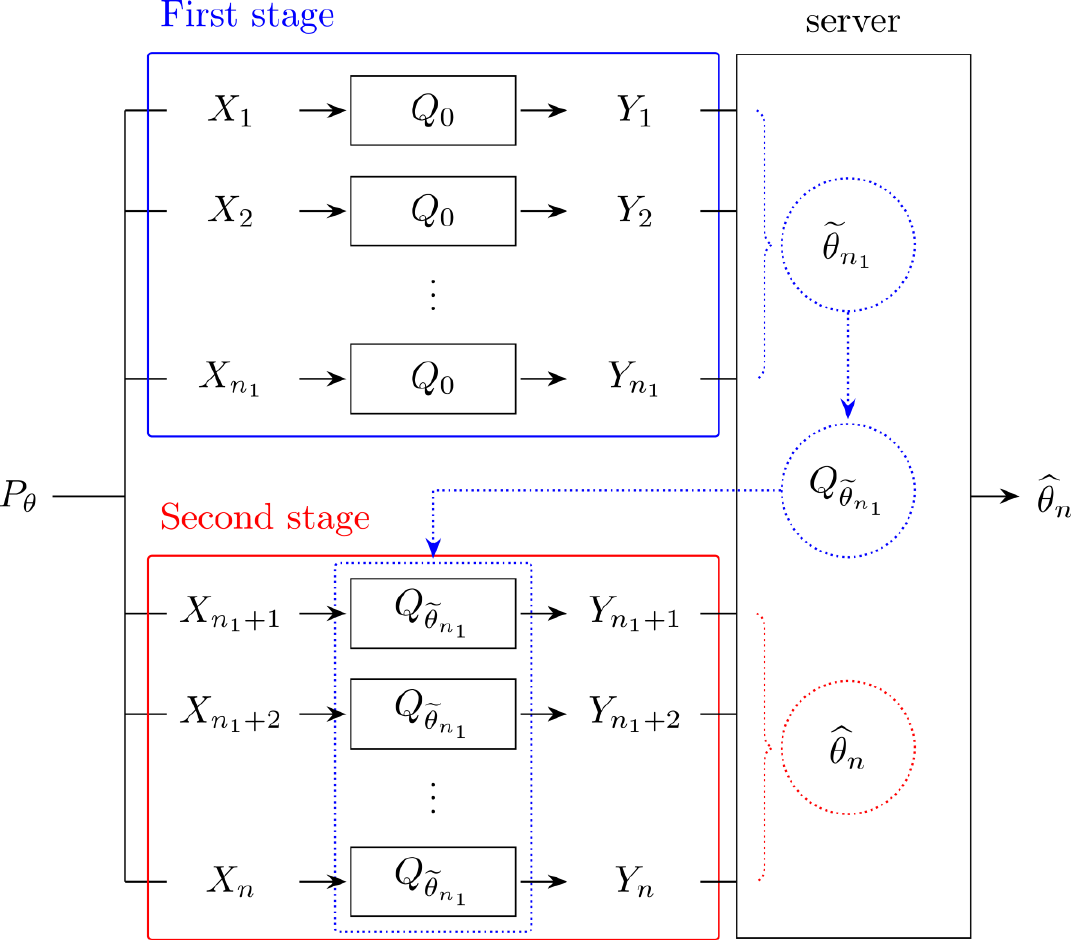}
    \caption{Two-stage locally private estimation.
    The first-stage releases yield a private preliminary
    estimate $\widetilde\theta_{n_1}$, which is used
    to select the second-stage mechanism.}
    \label{fig:two_stage}
\end{figure}

The optimization in \eqref{eq:pointwise_private_fi} is pointwise in $\theta$ and ranges over $\epsilon$-LDP mechanisms with arbitrary measurable output spaces.
Although the efficiency bound applies to sequentially interactive protocols, $I_{\epsilon,\theta}^{*}(\mathcal P)$ is defined by optimizing over single-user mechanisms.
If $\theta$ were known and the supremum in \eqref{eq:pointwise_private_fi} were attained by $Q_\theta^\star$,
\footnote{If the supremum is not attained, one may instead consider mechanisms with Fisher information arbitrarily close to $I_{\epsilon,\theta}^{*}(\mathcal P)$.}
applying $Q_\theta^\star$ independently across users, together with an asymptotically efficient estimator for the induced privatized model, would attain the bound in \eqref{eq:private_efficiency_limit}.
In the estimation problem of interest, however, $\theta$ is unknown, so the optimal mechanism $Q_\theta^\star$ cannot generally be selected in advance. 
Steinberger's two-stage construction in~\cite[Sections~4.2--4.3]{steinberger2024efficiency}, illustrated in Fig.~\ref{fig:two_stage}, addresses this difficulty by using a private preliminary estimate to select the second-stage mechanism.
The first $n_1$ users apply a fixed preliminary $\epsilon$-LDP mechanism, and the server uses their releases to obtain a consistent preliminary estimate $\widetilde\theta_{n_1}$.
The remaining users then apply a common mechanism selected to nearly maximize the private Fisher information at this estimate, and the server computes a conditional MLE from their releases.
Because the second-stage mechanism depends on the first-stage releases, the resulting protocol is sequentially interactive.
Under the conditions of \cite[Theorem~4.12]{steinberger2024efficiency}, a consistent conditional MLE is regular under the resulting protocol sequence, and the resulting private estimation procedure attains the optimal asymptotic precision at $\theta$.

Steinberger's construction establishes a general route to asymptotic efficiency, but implementing it requires approximating the infinite-dimensional optimization in \eqref{eq:pointwise_private_fi}.
To this end, Steinberger discretizes the observation space using a consistent quantizer~\cite[Definition~3 and Lemma~4.4]{steinberger2024efficiency} and solves the resulting finite-alphabet mechanism-design problem by linear programming.
Under the regularity conditions of \cite[Theorem~4.11]{steinberger2024efficiency}, the optimal private Fisher information of these finite problems converges to $I_{\epsilon,\theta}^{*}(\mathcal P)$ as the quantization is refined. 
Despite this convergence guarantee, the approach faces two computational challenges, as discussed in~\cite[Section~5]{steinberger2024efficiency}.
First, Steinberger's general construction of consistent quantizers is computationally demanding (see the proof of Lemma~4.4 in~\cite{steinberger2024efficiency}).
Although simpler quantizers may be available for specific models, their consistency must be established separately for each model.
Second, even after a quantizer has been constructed, the resulting optimization can be computationally prohibitive.
For an $M$-cell quantization, the explicit staircase linear program has $2^M$ variables and $M$ equality constraints~\cite{kairouz2016extremal}.
Constructing and storing its constraint matrix alone requires $\Theta(M2^M)$ time and memory, before solving the program.
Consequently, although refining the quantization improves the approximation in the asymptotic sense, the exponential growth of the finite-alphabet optimization limits the grid resolutions that can be handled computationally.

We address both computational limitations of Steinberger's approach by identifying a common, pointwise-optimal class of privacy mechanisms that avoids model-specific quantizer construction and enables polynomial-time optimization.
We first show that the optimal private Fisher information depends on the statistical model only through the distribution of its scalar score at the parameter of interest.
Building on this reduction, we establish that score-threshold randomized response (STRR), which partitions the score into intervals and applies randomized response to the interval labels, can approach the unrestricted optimum arbitrarily closely for general scalar score distributions and every $\epsilon>0$.
We also identify a sufficient privacy range in which binary STRR is optimal.
To extend these pointwise results to estimation with an unknown parameter, we establish measurable selection and stability of finite-grid optimal STRR mechanisms and show that, under suitable conditions, they yield an asymptotically efficient procedure within Steinberger's two-stage framework.

The STRR characterization also provides the basis for efficient computation.
A common sequence of refining score quantizers eliminates the need for model-specific consistent quantizer constructions.
Given the cell statistics on an $M$-cell score grid, we use dynamic programming to optimize the output alphabet size and score thresholds jointly in $O(M^3)$ worst-case time.
This yields the exact finite-grid optimum without an exponential-size staircase linear program. 
We further derive a computable bound on the information loss relative to $I_{\epsilon,\theta}^{*}(\mathcal P)$, allowing the accuracy of finite-grid solutions to be assessed.
Section~\ref{sec:strr_optimality_two_stage} develops the pointwise optimality of STRR and establishes conditions for asymptotically efficient two-stage estimation, while Section~\ref{sec:grid-computation} presents the finite-grid optimization algorithm and its approximation guarantees.

\section{Score-Threshold Randomized Response: Pointwise Optimality and Two-Stage Estimation}
\label{sec:strr_optimality_two_stage}

We characterize the pointwise supremum of private Fisher information by showing that it suffices to consider score-threshold randomized response (STRR) mechanisms acting on the scalar score. Building on this characterization, we develop a two-stage procedure that calibrates the STRR mechanism at a private preliminary estimate and, under suitable conditions, attains the optimal asymptotic precision with an asymptotically efficient second-stage estimator.
Throughout this section, we work under Assumption~\ref{ass:dqm}.
For $X\sim P_\theta$, let
\begin{equation}
    S_\theta:=s_\theta(X),
    \qquad
    F_\theta:=(s_\theta)_\#P_\theta
\end{equation}
denote the scalar score and its distribution, respectively.

\subsection{Exact Reduction to the Score Space}
\label{sec:exact_score_reduction}
We first show that, at a fixed parameter value $\theta$, restricting attention to mechanisms acting only on the scalar score $S_\theta$ does not reduce the optimal private Fisher information. 
Specifically, every $\epsilon$-LDP mechanism acting on $X$ can be replaced by one acting only on $S_\theta$ while preserving the output distribution $QP_\theta$ and its first-order derivative $Q\dot P_\theta$.
Since this pair determines the private Fisher information as shown in Section~\ref{sec:private_information}, the reduction entails no loss at the reference value $\theta$.

To describe the corresponding model on the score space, fix $\theta\in\Theta$ and define
\begin{equation}
    \mathcal P^{s_\theta}
    :=
    \left\{
        (s_\theta)_\#P_{\theta'}:\theta'\in\Theta
    \right\},
    \label{eq:score_transformed_model}
\end{equation}
where $s_\theta$ remains fixed as $\theta'$ varies.
Measurable transformations preserve DQM, and the transformed model has distribution $F_\theta$ and score $z\mapsto z$ at $\theta'=\theta$.
Its derivative measure at $\theta'=\theta$ is therefore
\begin{equation}
    \!\!\!\dot F_\theta(C)
    :=[(s_\theta)_\#\dot P_\theta](C)=
    \int_C zF_\theta(dz),
    \qquad C\in\mathcal B(\mathbb R).
    \label{eq:score_derivative_measure}
\end{equation}
Thus, $F_\theta$ alone determines the distribution and its first-order derivative at the reference value.

\begin{theorem}
\label{thm:exact_score_reduction}
Fix $\theta\in\Theta$.
For every measurable output space $(\mathcal Y,\mathcal G)$ and every
$Q\in\mathcal Q_\epsilon(\mathcal X\to\mathcal Y)$, there exists
$\overline Q\in\mathcal Q_\epsilon(\mathbb R\to\mathcal Y)$ such that
\begin{equation}
    QP_\theta=\overline QF_\theta,
    \qquad
    Q\dot P_\theta=\overline Q\dot F_\theta.
    \label{eq:exact_score_pair_reduction}
\end{equation}
Conversely, for every
$\overline Q\in\mathcal Q_\epsilon(\mathbb R\to\mathcal Y)$,
there exists $Q\in\mathcal Q_\epsilon(\mathcal X\to\mathcal Y)$
satisfying these identities.
Consequently,
\begin{equation}
    I_{\epsilon,\theta}^{*}(\mathcal P)
    =
    \sup_{\overline Q\in\mathcal Q_\epsilon(\mathbb R)}
    I_\theta\left(\overline Q\mathcal P^{s_\theta}\right).
    \label{eq:score_space_private_fi}
\end{equation}
\end{theorem}

The theorem reduces mechanism design from the original observation space to the real line without changing the pointwise optimum.
Since $\dot F_\theta(dz)=zF_\theta(dz)$, this optimum depends on the model only through its score distribution $F_\theta$.
The equivalence is local at $\theta$, rather than an equivalence of the full statistical models.
This reduction forms the basis for the structured score-space mechanisms introduced next.
The proof is given in Appendix~\ref{app:proof_score_reduction}.

\subsection{Score-Threshold Randomized Response and Pointwise Optimality}
\label{sec:strr_class}
The score-space formulation in \eqref{eq:score_space_private_fi} still requires optimization over arbitrary $\epsilon$-LDP mechanisms on $\mathbb R$.
We now show that it suffices to partition the score into consecutive intervals and apply randomized response to the interval label.
We call this construction \textbf{score-threshold randomized response (STRR)}.
Restricting attention to STRR preserves the optimal private Fisher information and reduces mechanism design to selecting an output alphabet size and score thresholds.

For $K\in\mathbb N$, consider a threshold vector
$\tau=(\tau_0,\ldots,\tau_K)$ satisfying
\begin{equation}
    \tau_0=-\infty,\qquad
    \tau_K=\infty,\qquad
    \tau_{j-1}<\tau_j,\quad j\in[K].
    \label{eq:threshold_vector}
\end{equation}
Define the cells
\begin{equation}
    C_j(\tau)
    :=
    \{z\in\mathbb R:\tau_{j-1}<z\leq\tau_j\},
    \qquad j\in[K],
\end{equation}
and let $\mathcal T_K(F_\theta)$ contain the threshold vectors
for which every cell has positive probability:
\begin{equation}
    F_\theta(C_j(\tau))>0,\qquad j\in[K].
    \label{eq:positive_cell}
\end{equation}
For $\tau\in\mathcal T_K(F_\theta)$, the quantizer
$T_\tau:\mathbb R\to[K]$ assigns each score to its interval label.
This interval structure also arises in nonprivate distributed estimation, where a score-function quantizer attains the maximum Fisher information at a given parameter value for a fixed output alphabet size~\cite[Theorem~1]{venkitasubramaniam2005quantization}.

\begin{definition}
\label{def:strr}
For $K\in\mathbb N$ and $\tau\in\mathcal T_K(F_\theta)$,
the \textbf{$(K,\tau)$-STRR mechanism} is the Markov kernel
$\overline Q_{K,\tau}\in\mathcal Q_\epsilon(\mathbb R\to[K])$
defined by
\begin{equation}
    \overline Q_{K,\tau}(y\mid z)
    :=
    \frac{
        1+(e^\epsilon-1)\mathbbm{1}\{T_\tau(z)=y\}
    }{
        K+e^\epsilon-1
    },
    \label{eq:strr_score_space_kernel}
\end{equation}
for $z\in\mathbb R$ and $y\in[K]$.
\end{definition}

Thus, the mechanism releases the true interval label with
probability $e^\epsilon/(K+e^\epsilon-1)$ and each other label
with probability $1/(K+e^\epsilon-1)$.
For $K=1$, it is constant.
On the original observation space, the corresponding mechanism
is $\overline Q_{K,\tau}\circ s_\theta$.

To express its private Fisher information, define the probability
and score mass of each cell:
\begin{equation}
    p_j(\tau):=F_\theta(C_j(\tau)),
    \qquad
    d_j(\tau):=\int_{C_j(\tau)}zF_\theta(dz).
    \label{eq:score_cell_statistics}
\end{equation}
These quantities determine the output distribution and its derivative.
Since $\sum_{j=1}^K d_j(\tau)=\mathbb E_\theta[S_\theta]=0$,
we obtain
\begin{align}
    [\overline Q_{K,\tau}F_\theta](\{y\})
    &=
    \frac{1+(e^\epsilon-1)p_y(\tau)}
         {K+e^\epsilon-1},\\
    [\overline Q_{K,\tau}\dot F_\theta](\{y\})
    &=
    \frac{(e^\epsilon-1)d_y(\tau)}
         {K+e^\epsilon-1}.
\end{align}
Consequently,
\begin{align}
    I_{\epsilon,\theta}^{\mathrm{STRR}}(K,\tau)
    &:=
    I_\theta\left(
        (\overline Q_{K,\tau}\circ s_\theta)\mathcal P
    \right)\\
    &=
    I_\theta\left(
        \overline Q_{K,\tau}\mathcal P^{s_\theta}
    \right)\\
    &=
    \frac{(e^\epsilon-1)^2}{K+e^\epsilon-1}
    \sum_{y=1}^K
    \frac{d_y(\tau)^2}
         {1+(e^\epsilon-1)p_y(\tau)}.
    \label{eq:strr_fisher_information}
\end{align}

The following theorem establishes that this structured class suffices for pointwise optimality.

\begin{theorem}
\label{thm:strr_optimality}
Fix $\theta\in\Theta$.
Then
\begin{equation}
    I_{\epsilon,\theta}^{*}(\mathcal P)
    =
    \sup_{\substack{
        K\in\mathbb N\\
        \tau\in\mathcal T_K(F_\theta)
    }}
    I_{\epsilon,\theta}^{\mathrm{STRR}}(K,\tau).
    \label{eq:strr_optimality}
\end{equation}
\end{theorem}

\begin{proof}
By Theorem~\ref{thm:exact_score_reduction}, it suffices to work on the scalar score space.
Let $T:\mathbb R\to[M]$ be a finite interval quantizer with thresholds $-\infty=\gamma_0<\cdots<\gamma_M=\infty$.
Define the optimal private Fisher information of this quantized experiment by
\begin{equation}
    V_{\epsilon,\theta}(T)
    :=
    \sup_{R\in\mathcal Q_\epsilon([M])}
    I_\theta\left(
        (R\circ T)\mathcal P^{s_\theta}
    \right).
    \label{eq:finite_experiment_value}
\end{equation}
For this quantized experiment, there exist $K\in[M]$ and $\tau\in\mathcal T_K(F_\theta)$, with every interior threshold of $\tau$ belonging to $\{\gamma_1,\ldots,\gamma_{M-1}\}$, such that
\begin{equation}
    V_{\epsilon,\theta}(T)
    =
    I_{\epsilon,\theta}^{\mathrm{STRR}}(K,\tau).
    \label{eq:finite_strr_optimality}
\end{equation}
This finite-grid characterization follows by expressing the Fisher-information objective as a positive multiple of a privatized Pearson $\chi^2$-divergence and applying Ghazi~\emph{et al.}~\cite[Corollary~3.2]{ghazi2026sort}.
Thus, an optimal mechanism on the finite grid merges consecutive cells and applies randomized response to the resulting block labels.

To pass from the finite-grid problems to the original score-space problem, fix a parameter-independent sequence of finite interval quantizers $T_m:\mathbb R\to[M_m]$.
The quantizers are chosen so that their two tail boundaries are symmetric about zero and, as $m\to\infty$, tend to $-\infty$ and $\infty$, respectively, while the maximum width of the bounded cells tends to zero.
An approximation bound that is uniform over $\epsilon$-LDP mechanisms, together with the square integrability of $S_\theta$, yields
\begin{equation}
    V_{\epsilon,\theta}(T_m)
    \to
    I_{\epsilon,\theta}^{*}(\mathcal P).
    \label{eq:finite_score_value_convergence}
\end{equation}
The verifications of \eqref{eq:finite_strr_optimality} and \eqref{eq:finite_score_value_convergence} are given in Appendix~\ref{app:technical_lemmas}.

By \eqref{eq:finite_strr_optimality}, each $V_{\epsilon,\theta}(T_m)$ is attained by an STRR mechanism.
Equation~\eqref{eq:finite_score_value_convergence} therefore implies that the STRR supremum is at least $I_{\epsilon,\theta}^{*}(\mathcal P)$.
The reverse inequality follows because every STRR mechanism is $\epsilon$-LDP.
\end{proof}

Building on the finite-alphabet ordered-partition result of Ghazi~\emph{et al.}~ \cite{ghazi2026sort}, Theorem~\ref{thm:strr_optimality} establishes that STRR mechanisms can approach the optimal private Fisher information arbitrarily closely for general scalar score distributions, including continuous distributions with unbounded support. 
Although this equality does not by itself guarantee attainment, the following corollary, proved in Appendix~\ref{app:proof_strr_attainment}, gives sufficient conditions for a finite STRR mechanism to attain the optimum.

\begin{corollary}
\label{cor:strr_attainment}
Fix $\theta\in\Theta$.
If $F_\theta$ is atomless or has finite support, there exist $K_{\epsilon,\theta}^{\star}\in\mathbb N$ and $\tau_{\epsilon,\theta}^{\star}\in\mathcal T_{K_{\epsilon,\theta}^{\star}}(F_\theta)$ such that
\begin{equation}
    I_{\epsilon,\theta}^{*}(\mathcal P)
    =
    I_{\epsilon,\theta}^{\mathrm{STRR}}
    \left(
        K_{\epsilon,\theta}^{\star},
        \tau_{\epsilon,\theta}^{\star}
    \right).
    \label{eq:strr_attainment}
\end{equation}
\end{corollary}

The general optimality of STRR raises a natural question: when are two output symbols sufficient to attain the optimal private Fisher information?
The following theorem, proved in Appendix~\ref{app:proof_binary_sufficiency}, answers this question by identifying a sufficient privacy range determined by the score distribution.
In particular, binary STRR is pointwise optimal for every $0<\epsilon\le\ln 2$, regardless of the underlying score distribution, and the guaranteed range can extend beyond $\ln 2$.
\footnote{Kairouz~\emph{et al.}~\cite[Theorem~5]{kairouz2016extremal} establish a related binary optimality result for finite-input experiments, with a cutoff depending on the pair of input distributions.}

\begin{theorem}
\label{thm:strr_binary_sufficiency}
Fix $\theta\in\Theta$ with $I_\theta(\mathcal P)>0$, and define
\begin{equation}
    r_\theta
    :=
    \frac{(\mathbb E_\theta|S_\theta|)^2}
         {I_\theta(\mathcal P)},
    \qquad
    q_\theta:=P_\theta(S_\theta\le0).
    \label{eq:binary_score_statistics}
\end{equation}
If $4q_\theta(1-q_\theta)>r_\theta$, let $b_\theta$ be the unique positive solution of
\begin{equation}
    [4q_\theta(1-q_\theta)-r_\theta]b_\theta^2
    +(2-3r_\theta)b_\theta-2=0,
    \label{eq:binary_cutoff_equation}
\end{equation}
and otherwise set $b_\theta:=\infty$.
Define the sufficient binary-optimality cutoff by
\begin{equation}
    \epsilon_\theta^{\mathrm{bin}}
    :=
    \ln(1+\max\{1,b_\theta\})
    \ge\ln 2.
\end{equation}
Then, for every $0<\epsilon\le\epsilon_\theta^{\mathrm{bin}}$,
\begin{equation}
    I_{\epsilon,\theta}^{*}(\mathcal P)
    =
    \sup_{\tau\in\mathcal T_2(F_\theta)}
    I_{\epsilon,\theta}^{\mathrm{STRR}}(2,\tau).
    \label{eq:binary_strr_sufficiency}
\end{equation}
\end{theorem}

Thus, throughout this range, restricting the mechanism to binary STRR incurs no loss in optimal private Fisher information, even relative to $\epsilon$-LDP mechanisms with arbitrary output spaces.
For Gaussian mean estimation, the zero score threshold is optimal among binary STRR mechanisms.
\footnote{Binary randomized response is a binary symmetric channel with crossover probability $(1+e^\epsilon)^{-1}$, so the Gaussian threshold result in \cite[Equations~(21)--(23)]{fang2013onebit} directly applies.}
With $q_\theta=1/2$ and $r_\theta=2/\pi$, Theorem~\ref{thm:strr_binary_sufficiency} guarantees that the resulting sign mechanism is globally optimal for $0<\epsilon\le 1.17$.
This extends the sufficient range $0<\epsilon\le 1.04$ established by Kalinin and Steinberger~\cite[Theorem~1]{kalinin2025efficient}.

The binary-optimality guarantee can be even stronger.
When the score distribution has two-point support, $b_\theta=\infty$, so binary STRR is optimal for every $\epsilon>0$.
The Laplace location family provides a concrete example.

\begin{example}
For the Laplace location family with known scale $\sigma>0$, the density and score are
\begin{equation}
    p_\theta(x)
    =
    \frac{1}{2\sigma}
    e^{-|x-\theta|/\sigma},
    \qquad
    S_\theta
    =
    \frac{\operatorname{sgn}(X-\theta)}{\sigma}.
\end{equation}
The score takes only two values, with $q_\theta=1/2$ and $r_\theta=1$.
Hence $b_\theta=\infty$, and binary randomized response applied to $\mathbbm{1}\{X>\theta\}$ is pointwise optimal for every $\epsilon>0$.
The optimal private Fisher information is
\begin{equation}
    I_{\epsilon,\theta}^{*}(\mathcal P)
    =
    \frac{1}{\sigma^2}
    \left(
        \frac{e^\epsilon-1}{e^\epsilon+1}
    \right)^2.
    \label{eq:laplace_private_information}
\end{equation}
\end{example}

\subsection{Two-Stage Estimation with STRR}
\label{sec:measurable_strr_selection}

The preceding results establish the pointwise optimality of STRR mechanisms when the parameter used for mechanism design is fixed.
In the estimation problem, however, the true parameter is unknown, so an optimal STRR mechanism cannot generally be selected directly.
We address this issue by adopting Steinberger's two-stage framework, in which a private preliminary estimate is used to calibrate the second-stage mechanism.
We show that finite-grid optimal STRR mechanisms can be selected measurably and that their private Fisher information at the true parameter converges to the pointwise optimum as the grid is refined and the calibration error vanishes.
With an asymptotically efficient estimator for the resulting second-stage experiment, the two-stage procedure attains the optimal asymptotic precision under $\epsilon$-LDP.

We impose the following regularity condition on how the model and its score depend on the parameter.

\begin{assumption}
\label{ass:parameterwise_score_regularity}
The densities and scores in Assumption~\ref{ass:dqm} admit versions such that:
\begin{enumerate}
    \item The mappings $(x,\theta)\mapsto p_\theta(x)$ and $(x,\theta)\mapsto s_\theta(x)$ are jointly measurable.
    \item The mapping $\theta\mapsto s_\theta\sqrt{p_\theta}$ is continuous from $\Theta$ into $L^2(\mu)$.
\end{enumerate}
\end{assumption}

Together, Assumptions~\ref{ass:dqm} and~\ref{ass:parameterwise_score_regularity} provide regularity conditions for the scalar-parameter setting, analogous to Conditions~(C1)--(C3) in~\cite[Section~4.2]{steinberger2024efficiency}.

To implement the two-stage approach, we need a family of STRR mechanisms that can be selected from an estimated parameter and remain informative when that estimate differs from the true parameter.
We allow the score grid to depend on the calibration value and formulate a sufficient condition for stability in terms of the score quantization error.
For a finite interval quantizer $T$, define the conditional mean score
\begin{equation}
    S_{\theta,T}
    :=
    \mathbb E_\theta
    \left[
        S_\theta\mid T(S_\theta)
    \right].
    \label{eq:quantized_score}
\end{equation}

For each grid level $m$ and calibration value $\eta$, let $Q_{m,\eta}$ denote a selected STRR mechanism.
The following proposition establishes two key properties: the mechanisms can be selected measurably to attain the exact finite-grid optimum, and their Fisher information converges to the unrestricted pointwise optimum as the grid is refined and the calibration error vanishes.
\footnote{Steinberger obtains measurable near-optimal mechanisms by quantizing the sample space and optimizing over finite-alphabet LDP mechanisms~\cite[Lemma~4.6 and Theorem~4.11]{steinberger2024efficiency}.
Here, the selected mechanisms are additionally restricted to STRR.}

\begin{proposition}[Measurable STRR selection and stability]
\label{prop:measurable_strr_selection}
Suppose that Assumptions~\ref{ass:dqm} and~\ref{ass:parameterwise_score_regularity} hold. 
For each $m\in\mathbb N$ and $\eta\in\Theta$, let $T_{m,\eta}:\mathbb R\to[M_m]$ be an interval quantizer, possibly with null cells.
Assume that $(\eta,z)\mapsto T_{m,\eta}(z)$ is measurable for each $m$ and that, for every $\theta\in\Theta$,
\begin{equation}
    \|S_\eta-S_{\eta,T_{m,\eta}}\|_{L^2(P_\eta)}
    \to 0
    \label{eq:joint_quantization_consistency}
\end{equation}
as $m\to\infty$ and $\eta\to\theta$ jointly.
Then there exists a family of mechanisms
\begin{equation}
    Q_{m,\eta}
    \in\mathcal Q_\epsilon(\mathcal X\to[M_m]),
    \qquad
    (m,\eta)\in\mathbb N\times\Theta,
\end{equation}
such that $(\eta,x)\mapsto Q_{m,\eta}(y\mid x)$ is measurable for every $m$ and $y\in[M_m]$, and the following properties hold.
\begin{enumerate}
    \item \textbf{Finite-grid optimality.}
    For each $(m,\eta)$, $Q_{m,\eta}$ applies $(K,\tau)$-STRR to the score $s_\eta(x)$ for some $K\in[M_m]$ and $\tau\in\mathcal T_K(F_\eta)$ whose interior thresholds are boundaries of $T_{m,\eta}$. 
    It attains the finite-grid optimum:
    \begin{equation}
        I_{\eta}(Q_{m,\eta}\mathcal P)
        =
        V_{\epsilon,\eta}(T_{m,\eta}).
        \label{eq:finite_grid_exact_optimality}
    \end{equation}

    \item \textbf{Stability under calibration.}
    For every $\theta\in\Theta$,
    \begin{equation}
        I_{\theta'}(Q_{m,\eta}\mathcal P)
        \rightarrow
        I_{\epsilon,\theta}^{*}(\mathcal P)
        \label{eq:strr_selection_stability}
    \end{equation}
    as $m\to\infty$ and $(\eta,\theta')\to(\theta,\theta)$ jointly.
\end{enumerate}
\end{proposition}
Here, $\eta$ denotes the parameter used to calibrate the mechanism, whereas $\theta'$ denotes the parameter at which its Fisher information is evaluated, with the mechanism held fixed.
The first property ensures that finite-grid optimal STRR mechanisms can be selected measurably using a random preliminary estimate.
The second guarantees that their Fisher information converges to the unrestricted pointwise optimum as the score grid is refined and the calibration and evaluation parameters approach the true parameter, including along local alternatives.
The parameter-independent quantizers $T_m$ used in the proof of Theorem~\ref{thm:strr_optimality} satisfy~\eqref{eq:joint_quantization_consistency}. 
The proof is given in Appendix~\ref{app:proof_finite_grid_selection}.

These properties provide the mechanism-selection guarantees needed to apply STRR within Steinberger's two-stage framework.
To achieve optimal asymptotic precision, it remains to ensure that the estimator is efficient for the selected private experiment.
The following corollary shows that the two-stage STRR procedure attains the optimal asymptotic precision when the preliminary estimator is consistent and the second-stage estimator is asymptotically efficient for the selected experiment.

\begin{corollary}[Optimal asymptotic precision of two-stage STRR]
\label{cor:two_stage_strr}
Suppose that Assumptions~\ref{ass:dqm} and~\ref{ass:parameterwise_score_regularity} hold, and let $\{Q_{m,\eta}\}$ be the family in Proposition~\ref{prop:measurable_strr_selection}.
Fix $\theta\in\Theta$ with $I_{\epsilon,\theta}^{*}(\mathcal P)>0$.
Let $n_1=n_1(n)\to\infty$, $n_1/n\to0$, $n_2=n-n_1$, and let $m_n\to\infty$ be a deterministic sequence of positive integers.

The first $n_1$ users independently apply a fixed mechanism $Q_0\in\mathcal Q_\epsilon(\mathcal X)$, yielding a preliminary estimator $\widetilde\theta_{n_1}\in\Theta$.
Conditional on this estimate, the remaining $n_2$ users independently apply the STRR mechanism $Q_{m_n,\widetilde\theta_{n_1}}$.
Let $\Pi_n$ denote the resulting protocol, and let $\widehat\theta_n$ be an estimator based on the preliminary estimate and the second-stage releases.

For every fixed $h\in\mathbb R$, consider the release law $R_{n,\theta+h/\sqrt n}$ induced by $\Pi_n$ under $P_{\theta+h/\sqrt n}^{\otimes n}$.
All convergence statements below are taken under this law.

\begin{enumerate}
    \item \textbf{Optimal information under
    estimated calibration.}
    If
    \begin{equation}
        \widetilde\theta_{n_1}
        \xrightarrow{P}\theta,
        \label{eq:preliminary_local_consistency}
    \end{equation}
    then
    \begin{equation}
        I_{\theta+h/\sqrt n}
        \left(
            Q_{m_n,\widetilde\theta_{n_1}}
            \mathcal P
        \right)
        \xrightarrow{P}
        I_{\epsilon,\theta}^{*}(\mathcal P).
        \label{eq:random_strr_information_convergence}
    \end{equation}

    \item \textbf{Optimal asymptotic precision.}
    If, in addition, the second-stage estimator is asymptotically efficient relative to the selected private experiment, in the sense that
    \begin{equation}
    \begin{aligned}
        &\sqrt{
            n_2 I_{\theta+h/\sqrt n}
            \left(
                Q_{m_n,\widetilde\theta_{n_1}}
                \mathcal P
            \right)
        }
        \left(
            \widehat\theta_n-\theta
            -\frac{h}{\sqrt n}
        \right)
        \\
        &\hspace{3em}
        \xrightarrow{d}\mathcal N(0,1),
        \label{eq:selected_experiment_efficiency}
    \end{aligned}
    \end{equation}
    then
    \begin{equation}
        \sqrt n
        \left(
            \widehat\theta_n-\theta
            -\frac{h}{\sqrt n}
        \right)
        \xrightarrow{d}
        \mathcal N\left(
            0,
            [I_{\epsilon,\theta}^{*}(\mathcal P)]^{-1}
        \right).
        \label{eq:two_stage_strr_efficiency}
    \end{equation}
\end{enumerate}

\end{corollary}
The proof is given in Appendix~\ref{app:proof_two_stage_strr}.
The efficiency condition in~\eqref{eq:selected_experiment_efficiency} can be satisfied by a conditional maximum likelihood estimator (MLE) over $\Theta$, provided that the estimator is consistent and the additional density smoothness conditions in Steinberger~\cite[Theorem~4.12]{steinberger2024efficiency} hold.
Section~\ref{subsec:two_stage_estimation} examines STRR-based two-stage procedures using conditional MLEs for Gaussian mean and generalized normal shape estimation and evaluates their finite-sample performance.

\section{Finite-Grid Optimization and Approximation Guarantees}
\label{sec:grid-computation}
We develop an efficient algorithm that computes an STRR mechanism attaining the exact finite-grid optimum and derive a computable upper bound on its information loss relative to the unrestricted optimum.
The algorithm optimizes the output alphabet size and score thresholds, while the bound quantifies the approximation error due to score quantization.

Fix $\theta\in\Theta$ with $I_\theta(\mathcal P)>0$ and an $M$-cell score grid $\gamma=(\gamma_0,\dots,\gamma_M)\in\mathcal T_M(F_\theta)$.
Let $T_\gamma$ be the corresponding interval quantizer, with cells $C_j=C_j(\gamma)$.
By the finite-grid characterization in \eqref{eq:finite_strr_optimality}, an optimal STRR mechanism on this fixed grid is obtained by partitioning the $M$ cells into $K\leq M$ consecutive blocks and applying randomized response to the block labels.
The block boundaries determine the STRR thresholds, so finite-grid optimization amounts to selecting both $K$ and the partition boundaries.
The resulting mechanism attains $V_{\epsilon,\theta}(T_\gamma)$, the maximum Fisher information achievable by applying an $\epsilon$-LDP mechanism to the quantized score $T_\gamma(S_\theta)$.
By \eqref{eq:finite_score_value_convergence}, these finite-grid optima converge to the unrestricted pointwise optimum $I_{\epsilon,\theta}^{*}(\mathcal P)$ along the refining score-grid sequence considered in Section~IV-B.

For each $j\in[M]$, the algorithm uses the probability and score mass of cell $C_j$, given by
\begin{equation}
    p_j:=F_\theta(C_j),
    \qquad
    d_j:=\int_{C_j}zF_\theta(dz).
\end{equation}

\subsection{Threshold Optimization}
For a fixed output alphabet size $K\in[M]$, we optimize the STRR thresholds by dynamic programming.
For $0\leq a<b\leq M$, the block comprising cells $a+1,\ldots,b$ has probability $\sum_{j=a+1}^{b}p_j$ and score mass $\sum_{j=a+1}^{b}d_j$.
Define its reward as
\begin{equation}
    r(a,b)
    :=
    \frac{
        \left(
            \sum_{j=a+1}^{b}d_j
        \right)^2
    }{
        1+(e^\epsilon-1)
        \sum_{j=a+1}^{b}p_j
    }.
    \label{eq:interval_reward}
\end{equation}
By \eqref{eq:strr_fisher_information}, the Fisher information of a $K$-block STRR mechanism equals the sum of its block rewards multiplied by $(e^\epsilon-1)^2/(K+e^\epsilon-1)$.
Since this factor is independent of the thresholds, maximizing Fisher information for fixed $K$ reduces to maximizing the total block reward.
We adapt the consecutive-partition dynamic program used in~\cite[Proposition~3.3]{ghazi2026sort} and~\cite[Algorithm~2]{ghazi2023regression} to this objective.

Let $D(k,b)$ denote the maximum total reward obtained by partitioning the first $b$ cells into $k$ consecutive blocks.
The base case is $D(1,b)=r(0,b)$ for $b\in[M]$.
For $2\leq k\leq b\leq M$, suppose the final block comprises cells $a+1,\ldots,b$.
The preceding $a$ cells must then form an optimal partition into $k-1$ blocks, yielding the recursion
\begin{equation}
    D(k,b)
    =
    \max_{k-1\leq a<b}
    \left\{
        D(k-1,a)+r(a,b)
    \right\}.
    \label{eq:dp_recursion}
\end{equation}
Thus, $D(K,M)$ gives the maximum total reward for a fixed $K$.
Optimizing also over the output alphabet size and using \eqref{eq:finite_strr_optimality}, we obtain
\begin{equation}
    V_{\epsilon,\theta}(T_\gamma)
    =
    (e^\epsilon-1)^2
    \max_{1\leq k\leq M}
    \frac{D(k,M)}{k+e^\epsilon-1}.
    \label{eq:dp_grid_value}
\end{equation}

\subsection{Output Alphabet Selection}

We now select the output alphabet size $K$ that maximizes the finite-grid Fisher information in \eqref{eq:dp_grid_value}.
Although evaluating all $K\in[M]$ would yield the exact optimum, we derive a stopping rule that can terminate the search early without sacrificing optimality.

To bound the performance of unexamined alphabet sizes, let $H(b)$ denote the maximum total reward over all consecutive partitions of the first $b$ grid cells, allowing any number of blocks.
Setting $H(0)=0$, we obtain
\begin{align}
    H(b)
    &= \max_{1\le k\le b} D(k,b) \\
    &= \max_{0\le a<b}
    \left\{H(a)+r(a,b)\right\},
    \label{eq:unconstrained_partition_reward}
\end{align}
for $b\in[M]$.
The second equality follows by separating the final block from the preceding partition.
Using prefix sums, all values $H(1),\ldots,H(M)$ can be computed in $O(M^2)$ time.

Suppose that alphabet sizes $1,\dots,K$ have been examined, where $K<M$, and let
\begin{equation}
    B_K :=
    \max_{1\le k\le K}
    \frac{D(k,M)}{k+e^\epsilon-1}
\end{equation}
denote the best normalized reward found so far.
For any unexamined size $k>K$, the definition of $H(M)$ gives $D(k,M)\le H(M)$, while $k+e^\epsilon-1\ge K+e^\epsilon$.
Hence,
\begin{equation}
    \frac{D(k,M)}{k+e^\epsilon-1}
    \le
    \frac{H(M)}{K+e^\epsilon}.
\end{equation}
The right-hand side bounds the normalized reward of every remaining alphabet size.
Consequently, if
\begin{equation}
    \frac{H(M)}{K+e^\epsilon}
    \le
    B_K,
    \label{eq:certified_stopping_rule}
\end{equation}
no larger alphabet size can improve the best value already attained.
The search may therefore stop while preserving the exact finite-grid optimum.

Algorithm~\ref{alg:grid_strr} combines the threshold optimization in
Section~V-A with this certified stopping rule.
It returns an optimal output alphabet size $K_\gamma^\star$, the corresponding STRR thresholds $\tau_\gamma^\star$, and the finite-grid optimum $V_{\epsilon,\theta}(T_\gamma)$.

\begin{algorithm}[t]
\caption{Finite-grid STRR optimization with certified stopping}
\label{alg:grid_strr}
\begin{algorithmic}[1]
\REQUIRE Privacy level $\epsilon$, grid $\gamma$, and cell statistics $\{(p_j,d_j)\}_{j=1}^{M}$

\STATE Form prefix sums of $\{p_j\}$ and $\{d_j\}$.
\STATE Set $H(0)\!\gets\!0$ and compute $H(1),\dots,H(M)$ using \eqref{eq:unconstrained_partition_reward}.
\STATE Set $D(1,b)\gets r(0,b)$ for $b=1,\dots,M$.
\STATE Set $K_\gamma^\star\gets1$ and $B^\star\gets D(1,M)/e^\epsilon$.

\FOR{$K=2,\dots,M$}
    \STATE Compute $D(K,b)$ for $b=K,\dots,M$ by \eqref{eq:dp_recursion} and store the smallest maximizing split index for each state $(K,b)$.

    \STATE Set $b_K\gets D(K,M)/(K+e^\epsilon-1)$.

    \IF{$b_K>B^\star$}
        \STATE Set $B^\star\gets b_K$ and $K_\gamma^\star\gets K$.
    \ENDIF

    \IF{$K<M$ and $\dfrac{H(M)}{K+e^\epsilon}\le B^\star$}
        \STATE \textbf{break}
    \ENDIF
\ENDFOR

\IF{$K_\gamma^\star=1$}
    \STATE Set $i_0\gets0$ and $i_1\gets M$.
\ELSE
    \STATE Recover $0=i_0<\cdots<i_{K_\gamma^\star}=M$ by traceback from $(K_\gamma^\star,M)$.
\ENDIF

\STATE Set $\tau_{\gamma,\ell}^\star\gets\gamma_{i_\ell}$ for $\ell=0,\dots,K_\gamma^\star$.

\STATE Set $V_{\epsilon,\theta}(T_\gamma) \gets(e^\epsilon-1)^2B^\star$.

\RETURN $\left(K_\gamma^\star,\tau_\gamma^\star, V_{\epsilon,\theta}(T_\gamma)\right)$.
\end{algorithmic}
\end{algorithm}

Prefix sums allow each block reward to be evaluated in constant time.
Letting $K_{\mathrm{stop}}$ denote the largest alphabet size examined, the algorithm takes $O(K_{\mathrm{stop}}M^2)$ time and $O(K_{\mathrm{stop}}M)$ memory, including the stored split points for traceback.
The worst-case complexities are $O(M^3)$ time and $O(M^2)$ memory.

\subsection{Finite-Grid Approximation Error}

The preceding algorithm attains the exact optimum $V_{\epsilon,\theta}(T_\gamma)$ on the chosen score grid.
We now quantify its gap from the unrestricted optimum $I_{\epsilon,\theta}^*(\mathcal P)$, which measures the information loss due to score quantization.
The following proposition bounds the finite-grid approximation error in terms of the discrepancy between the original score $S_\theta$ and its conditional mean $S_{\theta,T_\gamma}$ defined in~\eqref{eq:quantized_score}

\begin{proposition}[Approximation error bound]
\label{prop:grid_approximation_guarantee}
Fix $\epsilon>0$ and $\theta\in\Theta$ with $I_\theta(\mathcal P)>0$, and let $\gamma\in\mathcal T_M(F_\theta)$.
Let $b_-<0<b_+$ be the two solutions of
\begin{equation}
    |b|
    =
    \tanh(\epsilon/2)
    \mathbb E_\theta|S_\theta-b|.
    \label{eq:private_score_range}
\end{equation}
Define
\begin{equation}
\begin{aligned}
    \!\!\!\Delta_{\epsilon,\theta}(\gamma)
    :={}&
    2\tanh(\epsilon/2)(b_+-b_-)\\
    &\times
    \max_{t\in[b_-,b_+]}
    \mathbb E_\theta
    \left[
        (S_\theta-t)_+
        -
        (S_{\theta,T_\gamma}-t)_+
    \right],
\end{aligned}
\label{eq:grid_error_bound}
\end{equation}
where $x_+=\max\{x,0\}$.
Then
\begin{align}
    0
    &\le
    I_{\epsilon,\theta}^*(\mathcal P)
    -V_{\epsilon,\theta}(T_\gamma)
    \\&\le
    \min\left\{
        I_\theta(\mathcal P)
        -V_{\epsilon,\theta}(T_\gamma),
        \Delta_{\epsilon,\theta}(\gamma)
    \right\}.
    \label{eq:certified_grid_gap}
\end{align}
\end{proposition}

The proof is given in Appendix~\ref{app:grid_approximation_guarantee}.
The bound is computable from the score distribution and the grid: for any $t$, only the cell containing $t$ can contribute to the expectation in \eqref{eq:grid_error_bound}, because $z\mapsto(z-t)_+$ is affine on every other cell. 
The maximum is attained at $b_-$, $b_+$, or a cell mean $d_j/p_j$ in $[b_-,b_+]$.

The bound also provides a convergence guarantee.
For fixed $\epsilon$ and $\theta$, if $\|S_\theta-S_{\theta,T_\gamma}\|_{L^2(P_\theta)}\rightarrow 0$ along a sequence of score grids, then $\Delta_{\epsilon,\theta}(\gamma)\to0$.
Consequently, the finite-grid optima converge to $I_{\epsilon,\theta}^*(\mathcal P)$.
Thus, the algorithm provides an exact solution on each grid, together with a computable certificate of its approximation error relative to the unrestricted optimum.

\section{Applications and Numerical Experiments}
\label{sec:application}
We illustrate the proposed STRR approach through Gaussian mean estimation and generalized normal shape estimation.
We first assess the computational efficiency of Algorithm~\ref{alg:grid_strr} for finite-grid mechanism design.
We then calibrate STRR mechanisms at the true parameter and examine how score-grid resolution affects the attained private Fisher information and the upper bound on the gap to the unrestricted optimum. 
Finally, we evaluate the finite-sample estimation performance of the two-stage STRR procedure developed in Section~\ref{sec:measurable_strr_selection} when the parameter is unknown.
\subsection{Models and Score Grids}
\label{subsec:numerical_models}

For Gaussian mean estimation, we consider $X\sim \mathcal N(\theta,1)$ with $\theta\in\mathbb R$.
The score and nonprivate Fisher information are
\begin{equation}
    S_\theta=X-\theta,
    \qquad
    I_\theta(\mathcal P)=1.
\end{equation}
Since $S_\theta\sim N(0,1)$ for every $\theta$, the STRR optimization in score space is independent of the calibration value.

For generalized normal shape estimation, we fix the location and scale parameters at zero and one, respectively, and consider the family with density
\begin{equation}
    p_\theta(x)
    =
    \frac{\theta}{2\Gamma(1/\theta)}
    \exp\!\left(-|x|^\theta\right),
    \qquad \theta>0.
\end{equation}
The score for $\theta$ is
\begin{equation}
    S_\theta
    =
    \frac{1}{\theta}
    +\frac{\psi(1/\theta)}{\theta^2}
    -|X|^\theta\ln|X|,
\end{equation}
where $\psi$ is the digamma function and the last term is defined as zero at $X=0$.
Here, the score distribution depends on $\theta$, so the STRR optimization depends on the calibration value.
We evaluate this model at $\theta=4$, where the nonprivate Fisher information is approximately $0.01709$.

We use the same quantile rule to construct the score grid in both models.
At calibration $\eta$, the $M$-cell grid $\gamma_{M,\eta}$ has interior boundaries at the $j/M$ quantiles of $F_\eta$ for $j=1,\dots,M-1$.
For each fixed $\eta$, the conditional mean score $S_{\eta,T_{\gamma_{M,\eta}}}$ converges to $S_\eta$ in $L^2(P_\eta)$ as $M\to\infty$.
Consequently, for fixed $\epsilon$, the upper bound on the loss of private Fisher information in~\eqref{eq:certified_grid_gap} tends to zero.

\subsection{Computational Efficiency and Pointwise STRR Designs}
\label{subsec:computational_performance}

\paragraph{Runtime comparison}
We compare the runtime of Algorithm~\ref{alg:grid_strr} with those of explicit staircase linear programming (LP)~\cite{kairouz2016extremal,steinberger2024efficiency} and full dynamic programming (DP) over all output alphabet sizes.
Full DP uses the same recurrence as Algorithm~\ref{alg:grid_strr} to optimize the STRR design for every output alphabet size $K=1,\dots,M$.
The comparison with full DP therefore isolates the effect of certified stopping on runtime.

For this experiment, we use the Gaussian mean model at $\theta=0$ and set $\epsilon=4$.
We run the experiment in MATLAB R2025a on a machine equipped with an AMD Ryzen 9 9950X3D processor and 128 GB of RAM.
We evaluate all three methods at $M\in\{16,20,24\}$, and additionally evaluate full DP and Algorithm~\ref{alg:grid_strr} at $M\in\{100,500,1000\}$.
On each grid, the methods start from identical precomputed cell statistics and compute the finite-grid optimum in~\eqref{eq:finite_strr_optimality}.
We report the mean wall-clock time over six optimization calls after one warm-up call for each method and grid size.
The LP timing includes construction of the $M\times 2^M$ staircase matrix and solution of the equivalent dual with the HiGHS dual simplex algorithm~\cite{huangfu2018parallelizing} in MATLAB's Optimization Toolbox.
The timing for Algorithm~\ref{alg:grid_strr} includes the computation of $H(M)$ for certified stopping.

Table~\ref{tab:gaussian_runtime} shows that Algorithm~\ref{alg:grid_strr} has the lowest mean runtime at every tested grid size.
On every grid where the explicit LP was evaluated, full DP and Algorithm~\ref{alg:grid_strr} substantially reduced runtime by exploiting the STRR structure.
Algorithm~\ref{alg:grid_strr} stops at $K_{\mathrm{stop}}=5$ on every tested grid, so it skips more alphabet sizes as $M$ increases.
At $M=100$, $500$, and $1000$, certified stopping reduces the mean runtime relative to full DP by factors of approximately $6.6$, $43$, and $81$, respectively.

The memory required for the staircase matrix limits the explicit LP to the smaller grids in this comparison.
At $M=100$, the matrix alone would occupy approximately $1.01\times10^{33}$ bytes in double precision.
At the same grid size, full DP uses approximately $4.00\times10^4$ bytes to store the split indices needed to recover the optimal partition.
Algorithm~\ref{alg:grid_strr} uses approximately $1.62\times10^3$ bytes for its split indices and $808$ bytes for $H(0),\dots,H(M)$.

\begin{table}[t]
    \centering
    \caption{Mean runtime per optimization call (seconds)
    for Gaussian mean estimation at $\epsilon=4$. A dash indicates that the explicit LP was not evaluated due to the prohibitive memory requirements of the staircase matrix.}
    \label{tab:gaussian_runtime}
    \setlength{\tabcolsep}{6pt}
    \begin{tabular}{@{}cccc@{}}
        \toprule
& \multicolumn{1}{c}{LP-Based \cite{kairouz2016extremal,steinberger2024efficiency}}
& \multicolumn{2}{c}{STRR-Based} \\
        \cmidrule(lr){2-2}
        \cmidrule(lr){3-4}
        $M$ & Explicit LP & Full DP
        & Algorithm~\ref{alg:grid_strr} \\
        \midrule
        16   & $0.441$ & $1.04\times10^{-3}$ & $8.25\times10^{-4}$ \\
        20   & $11.0$  & $3.90\times10^{-4}$ & $3.18\times10^{-4}$ \\
        24   & $281$   & $6.06\times10^{-4}$ & $2.52\times10^{-4}$ \\
        \midrule
        100  & -- & $8.74\times10^{-3}$ & $1.32\times10^{-3}$ \\
        500  & -- & $2.99\times10^{-1}$ & $6.96\times10^{-3}$ \\
        1000 & -- & $1.56$              & $1.92\times10^{-2}$ \\
        \bottomrule
    \end{tabular}
\end{table}

\begin{figure*}[!t]
    \centering
    \begin{subfigure}{0.3\textwidth}
        \centering
        \includegraphics[width=\linewidth]{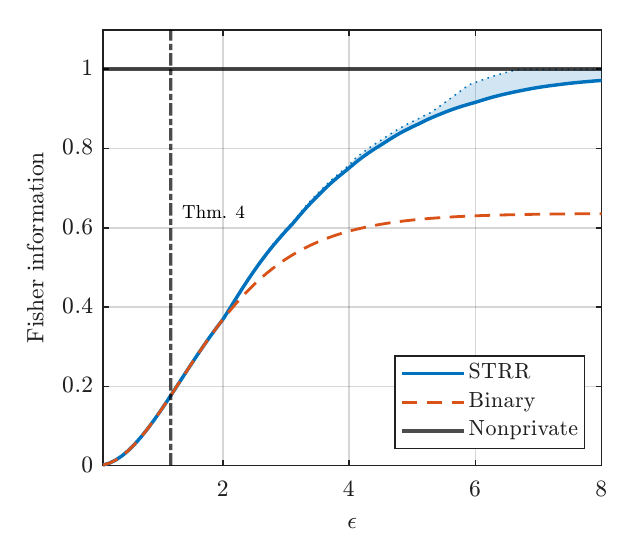}
        \caption{Private Fisher information, $M=24$.}
    \end{subfigure}
    \hfill
    \begin{subfigure}{0.3\textwidth}
        \centering
        \includegraphics[width=\linewidth]{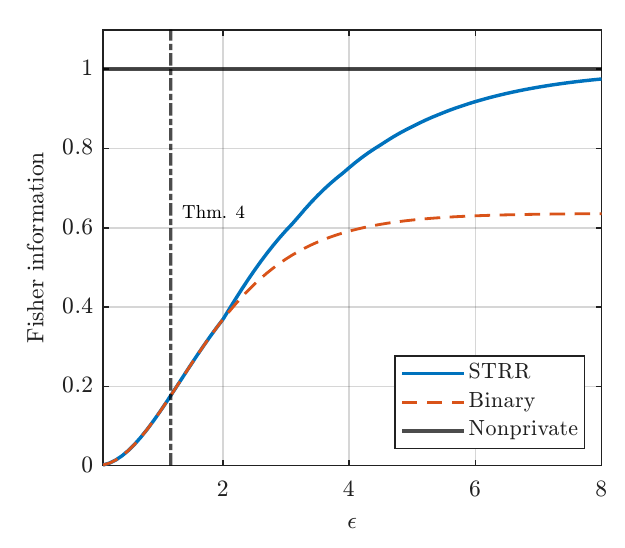}
        \caption{Private Fisher information, $M=1000$.}
    \end{subfigure}
    \hfill
    \begin{subfigure}{0.3\textwidth}
        \centering
        \includegraphics[width=\linewidth]{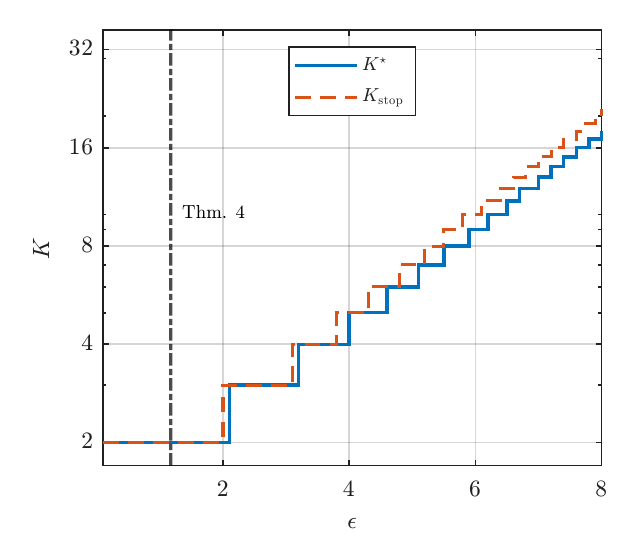}
        \caption{Alphabet sizes, $M=1000$.}
    \end{subfigure}
    \caption{Pointwise STRR designs for Gaussian mean estimation.}
    \label{fig:gaussian_experiments}
\end{figure*}

\begin{figure*}[!t]
    \centering
    \begin{subfigure}{0.3\textwidth}
        \centering
        \includegraphics[width=\linewidth]{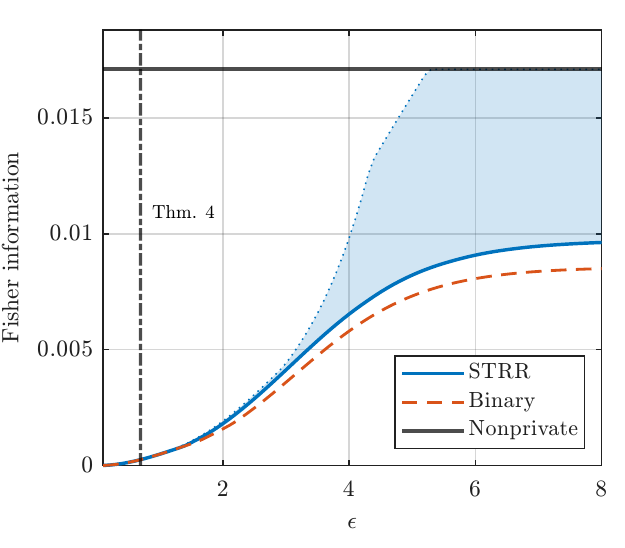}
        \caption{Private Fisher information, $M=24$.}
    \end{subfigure}
    \hfill
    \begin{subfigure}{0.3\textwidth}
        \centering
        \includegraphics[width=\linewidth]{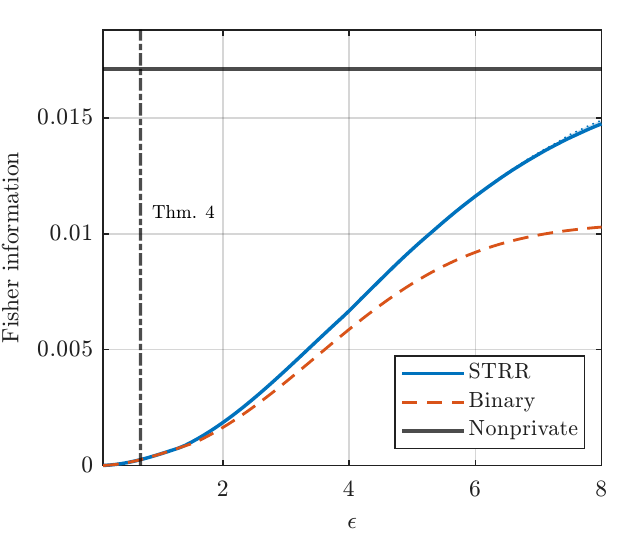}
        \caption{Private Fisher information, $M=1000$.}
    \end{subfigure}
    \hfill
    \begin{subfigure}{0.3\textwidth}
        \centering
        \includegraphics[width=\linewidth]{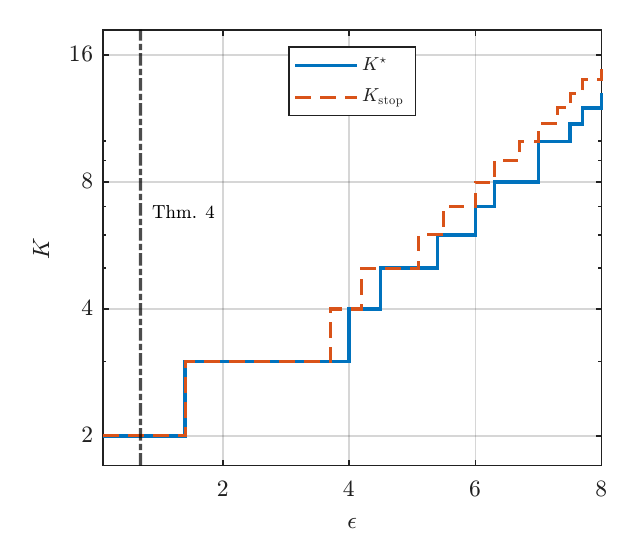}
        \caption{Alphabet sizes, $M=1000$.}
    \end{subfigure}
    \caption{Pointwise STRR designs for generalized normal shape estimation at $\theta=4$.}
    \label{fig:shape_experiments}
\end{figure*}

\paragraph{Pointwise designs and approximation bounds}
We next examine how score-grid resolution affects the attained private Fisher information and how close the attained Fisher information is to the optimal private Fisher information $I_{\epsilon,\theta}^*(\mathcal P)$.
For each model, we apply Algorithm~\ref{alg:grid_strr} at the true parameter $\theta$ for $0.1\le \epsilon\le 8$.
Figs.~\ref{fig:gaussian_experiments} and~\ref{fig:shape_experiments} show the results for Gaussian mean estimation and generalized normal shape estimation, respectively.

In each figure, panels (a) and (b) show the private Fisher information for $M=24$ and $M=1000$, respectively.
The curves labeled ``STRR'' and ``Binary'' show the finite-grid optimum and the maximum private Fisher information over binary STRR designs with a threshold at an interior boundary of the same grid, respectively.
The shaded bands extend from the ``STRR'' curves to the upper bound on $I_{\epsilon,\theta}^*(\mathcal P)$ obtained from~\eqref{eq:certified_grid_gap}.
Panel (c) shows the optimal output alphabet size $K_\gamma^\star$ and the largest size $K_{\mathrm{stop}}$ examined by the algorithm for $M=1000$.
The vertical line in each panel marks the cutoff up to which Theorem~\ref{thm:strr_binary_sufficiency} guarantees that binary STRR attains the unrestricted optimum.

On both grids, binary STRR attains the finite-grid optimum at the sampled privacy levels up to $\epsilon\approx 2.0$ for Gaussian mean estimation and $\epsilon\approx 1.3$ for shape estimation, beyond the respective sufficient cutoffs marked by the vertical lines.
In the Gaussian model, the best binary design uses the zero-score threshold and coincides with the sign mechanism in~\cite{kalinin2025efficient}.
Its finite-grid optimality at $\epsilon=2$ agrees with the numerical results in~\cite[Section~5.2]{steinberger2024efficiency}.

For Gaussian mean estimation, grid refinement primarily serves to certify the near-optimality of the coarse-grid design rather than to substantially improve the attained private Fisher information.
At $\epsilon\in\{2,4,6\}$, increasing $M$ from $24$ to $1000$ raises the attained information by less than $0.2\%$.
At these privacy levels, the upper bound on $I_{\epsilon,\theta}^{*}(\mathcal P)$ obtained from the $1000$-cell grid in~\eqref{eq:certified_grid_gap} is close to the information attained on the $24$-cell grid, thereby certifying the near-optimality of the coarse-grid design.
The coarse-grid bound alone may not provide such a tight guarantee, particularly at larger $\epsilon$, as indicated by the wider shaded region in Fig.~\ref{fig:gaussian_experiments}(a). In contrast, for generalized normal shape estimation, grid refinement can substantially improve the attained private Fisher information.
At $\theta=4$ and $\epsilon=6$, the $1000$-cell design attains $28.0\%$ more private Fisher information than the $24$-cell design, corresponding to a $21.9\%$ reduction in asymptotic variance for estimators that are asymptotically efficient under the respective mechanisms calibrated at $\theta$.
Grid refinement also yields a substantially tighter approximation guarantee: at the same privacy level, the upper bound on the gap to the unrestricted optimum decreases from $88.3\%$ to $0.21\%$ of the information attained on the respective grids.

Although the optimal STRR designs use far fewer output symbols than grid cells, a small output alphabet does not eliminate the need for a sufficiently fine score grid.
A coarse grid containing the optimal thresholds could attain the same private Fisher information, but these thresholds are generally unknown in advance and depend on the score distribution and privacy level.
Our approach avoids the need to identify suitable thresholds beforehand by using a common quantile rule to generate a fine grid and Algorithm~\ref{alg:grid_strr} to jointly optimize the output alphabet size and thresholds.
As shown in Figs.~\ref{fig:gaussian_experiments}(c) and~\ref{fig:shape_experiments}(c), certified stopping limits the search on the $1000$-cell grids to at most $21$ alphabet sizes for Gaussian mean estimation and $15$ for shape estimation across the tested privacy levels.
Thus, fine-grid optimization is computationally practical and can either certify the near-optimality of a coarse-grid design, as in the Gaussian model, or yield a substantially better design, as in the shape model.

\subsection{Finite-Sample Two-Stage Estimation}
\label{subsec:two_stage_estimation}

The preceding experiments evaluated STRR mechanisms calibrated at the true parameter.
We follow the two-stage framework of Corollary~\ref{cor:two_stage_strr} and calibrate the second-stage mechanism at a private preliminary estimate.
We evaluate the finite-sample mean squared error (MSE) of the resulting estimator in both models.

\paragraph{Estimation Procedure}
We first specify the two-stage procedure, which (i) obtains a preliminary estimate from binary randomized response and (ii) calibrates the STRR mechanism at that estimate and computes a conditional MLE from the resulting releases.

The first $n_1$ users apply binary randomized response at privacy level $\epsilon$ to $\mathbbm{1}\{X_i\in A\}$.
We use $A=(0,\infty)$ for Gaussian mean estimation and $A=[-1,1]$ for generalized normal shape estimation.
For a candidate parameter value $\theta'$, the probability of releasing a one under $P_{\theta'}$ is
\begin{equation}
    q_\epsilon(\theta')
    =
    \frac{1+(e^\epsilon-1)P_{\theta'}(X\in A)}
         {1+e^\epsilon}.
    \label{eq:experimental_pilot_probability}
\end{equation}
Since $q_\epsilon$ is strictly increasing in both models, the first-stage release distribution identifies the parameter.
To ensure a finite preliminary MLE exists, the server maximizes the Bernoulli likelihood over a compact interval $B_{n_1}$.
We take $B_{n_1}=[-n_1^{1/4},n_1^{1/4}]$ for the Gaussian mean and $B_{n_1}=[2n_1^{-1/4}, 2n_1^{1/4}]$ for the shape parameter, so the intervals expand to cover the respective parameter spaces.
Let $\bar Y_{n_1}=n_1^{-1}\sum_{i=1}^{n_1}Y_i$ denote the observed fraction of ones.
The Bernoulli likelihood is maximized at the parameter value in $B_{n_1}$ whose probability of releasing a one is closest to $\bar Y_{n_1}$.
Thus, the preliminary MLE is
\begin{equation}
    \widetilde\theta_{n_1} = \argmin_{\theta'\in B_{n_1}} \left|q_\epsilon(\theta')-\bar Y_{n_1}\right|.
\end{equation}

Let $Q_{M,\eta}$ denote the STRR mechanism that Algorithm~\ref{alg:grid_strr} computes on the $M$-cell equal-probability score grid $\gamma_{M,\eta}$ at calibration $\eta$.
The remaining $n_2=n-n_1$ users apply $Q_{M,\widetilde\theta_{n_1}}$.
For the second-stage MLE, the server restricts the parameter search to the interval
\begin{equation}
    W_n = \left\{\theta'\in B_{n_1}: \left|q_\epsilon(\theta')-q_\epsilon(\widetilde\theta_{n_1})\right|\le \sqrt{\frac{\ln (2n_1^3)}{2n_1}}\right\}.
\end{equation}
With this choice of radius, Hoeffding's inequality gives $\Pr_\theta(\theta\notin W_n)\le n_1^{-3}$ whenever $\theta\in B_{n_1}$.

Conditional on the first-stage releases, the second-stage releases are independent with common distribution $Q_{M,\widetilde\theta_{n_1}}P_\theta$.
The server computes a conditional MLE over $W_n$ as $
    \widehat\theta_n \in \argmax_{\theta'\in W_n}    \prod_{i=n_1+1}^{n}
    (Q_{M,\widetilde\theta_{n_1}}P_{\theta'})(\{Y_i\})$.  
If the conditional likelihood has multiple maximizers, the server selects one closest to the preliminary estimate $\widetilde\theta_{n_1}$.
 Appendix~\ref{app:estimator_verification} establishes the asymptotic performance of the two-stage estimation procedure in both models when $n_1\to\infty$ and $n_1/n\to0$.
The asymptotic precision of the two-stage estimator equals the finite-grid optimum $V_{\epsilon,\theta}(T_{\gamma_{M,\theta}})$ for fixed $M\ge2$ and the unrestricted optimum $I_{\epsilon,\theta}^{*}(\mathcal P)$ for $M=M_n\to\infty$.

\paragraph{Simulation Setup and Results}
We evaluate Gaussian mean estimation at $\theta=1$ and generalized normal shape estimation at $\theta=4$.
We use $M=1000$, $\epsilon\in\{2,4,6\}$, and $n\in\{10^4,2\times10^4,\dots,5\times10^4\}$.
The proposed procedure computes the preliminary estimate from the first $n_1=\lfloor\sqrt{n}\rfloor$ releases.
To assess whether the preliminary stage reduces MSE at the same total sample size, we include a one-stage comparator with a fixed calibration.
In this comparator, all $n$ users apply $Q_{M,\theta_0}$, with $\theta_0=0$ for the Gaussian mean and $\theta_0=2$ for the shape parameter.
Then the server maximizes the log-likelihood of all $n$ releases over $\mathbb R$ for the Gaussian mean and over $[2n^{-1/4},2n^{1/4}]$ for the shape parameter.
For the Gaussian mean, the server returns $\theta_0$ if the supremum of the log-likelihood is unattained.

\begin{figure*}[!t]
    \centering
    \begin{subfigure}{0.7\textwidth}
        \centering
        \includegraphics[width=.95\linewidth]{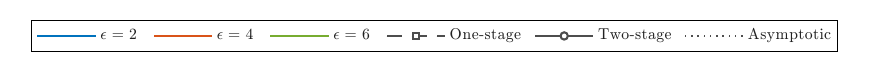}
    \end{subfigure}
    \hfill
    \begin{subfigure}{0.3\textwidth}
        \centering
        \includegraphics[width=\linewidth]{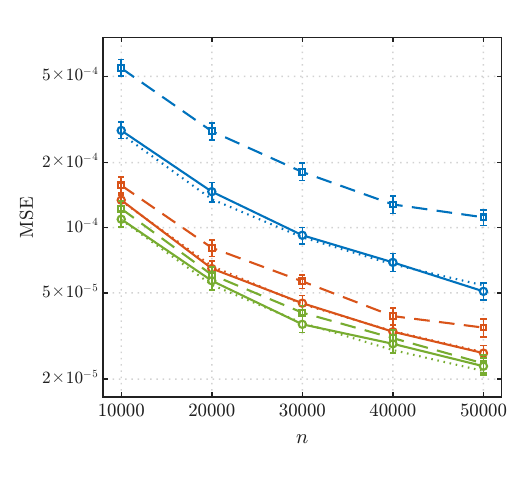}
        \caption{Gaussian mean estimation.}
    \end{subfigure}
    \begin{subfigure}{0.3\textwidth}
        \centering
        \includegraphics[width=\linewidth]{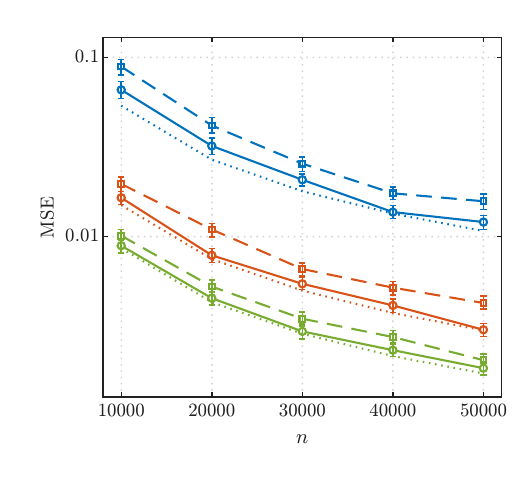}
        \caption{Generalized normal shape estimation.}
    \end{subfigure}
    \caption{Finite-sample MSE of the two-stage STRR estimator and the one-stage comparator.
    The dotted curves show the finite-grid references.
    The error bars show $95\%$ percentile bootstrap intervals.}
    \label{fig:two_stage_mse}
\end{figure*}

Fig.~\ref{fig:two_stage_mse} shows how the estimated MSE of each procedure varies with the total sample size $n$.
Each estimate is based on $1000$ Monte Carlo replications, and the error bars show $95\%$ percentile bootstrap confidence intervals from $500$ resamples of the squared errors.
The dotted curves show the fixed-grid asymptotic reference $[nV_{\epsilon,\theta}(T_{\gamma_{M,\theta}})]^{-1}$, which equals the asymptotic variance of the two-stage estimator divided by $n$.

The MSE decreases with $n$ under both procedures, and the two-stage procedure yields a lower MSE in both models at all privacy levels considered.
Since the true parameter $\theta$ is unknown, the one-stage comparator uses an STRR mechanism optimized on the score grid at a fixed reference value $\theta_0$.
A mismatch between $\theta_0$ and $\theta$ can substantially reduce the Fisher information per release at $\theta$, which helps explain the higher MSE of the one-stage comparator.
On the other hand, the MSE of the two-stage procedure closely follows the finite-grid asymptotic reference.
This agreement indicates that, at the sample sizes considered, calibration at a private preliminary estimate suffices to approach the MSE predicted for an STRR mechanism optimized at the true parameter.
These experiments show that our asymptotic analysis also describes the finite-sample performance of the two-stage procedure.

\section{Conclusion}
\label{sec:conclusion}

In this paper, we have shown that exploiting the structure of the scalar score enables computationally efficient optimal mechanism design for locally private parametric estimation.
The key insight is that the information relevant to mechanism design is captured entirely by the score and that optimal private Fisher information can be characterized by randomized response over interval partitions of the score space.
This structural characterization transforms a challenging mechanism-design problem into an interval partitioning problem, enabling exact polynomial-time optimization on finite score grids with a computable bound on the information loss due to quantization.
By integrating this approach into a two-stage estimation framework, we establish that the optimal asymptotic precision is attainable under suitable conditions even when the parameter is unknown.
These results bridge the gap between the theoretical attainability of optimal asymptotic precision and its computationally tractable realization.

Future work could quantify how preliminary estimation error affects the finite-sample risk of the two-stage procedure.
Another important direction is to extend the structural insights developed here to vector-valued parameters under a suitable criterion for the private Fisher information matrix.

\section*{Acknowledgment}
ChatGPT (GPT-6 series) was used to assist in the development and refinement of the proofs in Section~\ref{sec:strr_optimality_two_stage} and Appendices~\ref{app:proof_strr}--\ref{app:estimator_verification}.
It was also used to generate code for the numerical experiments in Section~\ref{sec:application} and to improve the language and readability of the manuscript.
The authors independently verified the mathematical arguments and results.
The authors take full responsibility for the content of this manuscript.

\bibliographystyle{IEEEtran}
\bibliography{ref}

\appendices

\section{Proofs for Section~\ref{sec:strr_optimality_two_stage}}
\label{app:proof_strr}

\subsection{Proof of Theorem~\ref{thm:exact_score_reduction}}
\label{app:proof_score_reduction}

Fix $\theta\in\Theta$, a measurable output space $(\mathcal Y,\mathcal G)$, and $Q\in\mathcal Q_\epsilon(\mathcal X\to\mathcal Y)$.
Since $(\mathcal X,\mathcal F)$ is a standard Borel space, there exists a regular conditional distribution $\kappa_\theta(dx\mid z)$ of $X$ given $S_\theta$ under $P_\theta$.
Define $\overline Q:=Q\circ \kappa_\theta$.
Randomized preprocessing preserves $\epsilon$-LDP, so $\overline Q\in\mathcal Q_\epsilon(\mathbb R\to\mathcal Y)$.
By construction, for every $B\in\mathcal G$,
\begin{equation}
    \overline Q(B\mid S_\theta)
    =\mathbb E_\theta[Q(B\mid X)\mid S_\theta]
    \quad\text{a.s.}
    \label{eq:conditional_score_mechanism}
\end{equation}
Hence, for any $F_\theta$-integrable function $h$, we have
\begin{align}
    \mathbb E_\theta[h(S_\theta)\overline Q(B\mid S_\theta)]&=\mathbb E_\theta[h(S_\theta)\mathbb E_\theta[Q(B\mid X)\mid S_\theta]]
    \\&=\mathbb E_\theta[h(S_\theta)Q(B\mid X)].
\end{align}
Since $\dot F_\theta(dz)=zF_\theta(dz)$ and $\dot P_\theta(dx)=s_\theta(x)P_\theta(dx)$, the choices $h(z)=1$ and $h(z)=z$ yield
\begin{align}
    [\overline Q F_\theta](B)=[QP_\theta](B),\qquad [\overline Q\dot F_\theta](B)=[Q\dot P_\theta](B).
\end{align}

Conversely, fix $\overline Q\in\mathcal Q_\epsilon(\mathbb R\to\mathcal Y)$ and define
\begin{equation}
    Q(B\mid x)
    :=
    \overline Q(B\mid s_\theta(x)).
\end{equation}
Then $Q\in\mathcal Q_\epsilon(\mathcal X\to\mathcal Y)$, and the definitions of $F_\theta$ and $\dot F_\theta$ yield the two identities in~\eqref{eq:exact_score_pair_reduction}.
Thus, for each output space, the two mechanism classes induce the same set of output distribution and derivative measure pairs at $\theta$.
Since each pair determines the private Fisher information, \eqref{eq:score_space_private_fi} directly follows from taking the supremum over all measurable output spaces.

\subsection{Completion of the Proof of Theorem~\ref{thm:strr_optimality}}
\label{app:technical_lemmas}
\subsubsection{Verification of \eqref{eq:finite_strr_optimality}}
\label{app:finite_ordered_reduction}
Let $T:\mathbb R\to[M]$ be a finite interval quantizer with thresholds $-\infty=\gamma_0<\cdots<\gamma_M=\infty$.
Null cells have zero probability and zero score mass and may be merged with adjacent cells without changing $V_{\epsilon,\theta}(T)$.
We may therefore assume that every cell has positive probability.

Let $C_j:=T^{-1}(\{j\})$ and write
\begin{equation}
    \!\!\!p_j:=F_\theta(C_j),
    \qquad
    d_j:=\int_{C_j}zF_\theta(dz),
    \qquad
    r_j:=\frac{d_j}{p_j}.    
\end{equation}
Since the cells are ordered intervals, $r_1<\cdots<r_M$.
Choose $\lambda>0$ sufficiently small such that $q_j:=p_j+\lambda d_j>0$.
Since $\sum_j d_j=0$, both $\mathbf p=(p_j)_{j\in[M]}$ and $\mathbf q = (q_j)_{j\in[M]}$ are probability vectors, and the likelihood ratio $q_j/p_j$ is strictly increasing in $j$.

By~\cite[Lemma~4.9]{steinberger2024efficiency}, it suffices to restrict the optimization in \eqref{eq:finite_experiment_value} to $R\in\mathcal Q_\epsilon([M]\to[M])$.
For every such $R$,
\begin{align}
    D_{\chi^2}
    \left(
        R\mathbf q
        \middle\|
        R\mathbf p
    \right)
    &=
    \lambda^2
    \sum_{y:\,[R\mathbf p](y)>0}
    \frac{
        \left(\sum_jR(y\mid j)d_j\right)^2
    }{
        \sum_jR(y\mid j)p_j
    }
    \\
    &=
    \lambda^2
    I_\theta\left((R\circ T)\mathcal P^{s_\theta}\right).
\end{align}
Thus, the finite-grid Fisher-information problem is equivalent to maximizing the Pearson $\chi^2$-divergence between the privatized distributions $R\mathbf q$ and $R\mathbf p$.

By~\cite[Corollary~3.2]{ghazi2026sort}, there exists an optimal mechanism $R$ that partitions the ordered cells into $K\in[M]$ consecutive blocks and applies $K$-ary randomized response to the block label.
The block boundaries define a threshold vector $\tau\in\mathcal T_K(F_\theta)$ whose interior thresholds belong to $\{\gamma_1,\ldots,\gamma_{M-1}\}$.
The corresponding $(K,\tau)$-STRR mechanism attains $V_{\epsilon,\theta}(T)$, which proves \eqref{eq:finite_strr_optimality}.

\subsubsection{Verification of \eqref{eq:finite_score_value_convergence}}
\label{app:finite_score_approximation}
We first show that every finite interval quantizer $T:\mathbb R\to[M]$ satisfies
\begin{align}
    0
    &\le
    I_{\epsilon,\theta}^{*}(\mathcal P)
    -V_{\epsilon,\theta}(T)\label{eq:finite_score_approximation_bound1}
    \\
    &\le
    2\sqrt{I_\theta(\mathcal P)}
    \left\|
        S_\theta-S_{\theta,T}
    \right\|_{L^2(P_\theta)}.\label{eq:finite_score_approximation_bound2}
\end{align}
Every $R\in\mathcal Q_\epsilon([M])$ induces $R\circ T\in\mathcal Q_\epsilon(\mathbb R)$.
Hence, \eqref{eq:score_space_private_fi} gives \eqref{eq:finite_score_approximation_bound1}.

To prove \eqref{eq:finite_score_approximation_bound2}, fix $Q\in\mathcal Q_\epsilon(\mathbb R\to\mathcal Y)$.
Let $\kappa_{\theta,T}(dz\mid j)$ be a regular conditional distribution of $S_\theta$ given $T(S_\theta)$ under $P_\theta$.
As in Appendix~\ref{app:proof_score_reduction}, define $R:=Q\circ\kappa_{\theta,T}$.
Then $R\in\mathcal Q_\epsilon([M]\to\mathcal Y)$, and for every $B\in\mathcal G$,
\begin{equation}
    R(B\mid T(S_\theta))
    =\mathbb E_\theta[Q(B\mid S_\theta)\mid T(S_\theta)]
    \quad\text{a.s.}
\end{equation}
For any $F_\theta$-integrable function $h$, we have
\begin{align}
    &\mathbb E_\theta[h(S_\theta)R(B\mid T(S_\theta))]\nonumber
    \\\quad&=\mathbb E_\theta[\mathbb E_\theta[h(S_\theta)\mid T(S_\theta)]R(B\mid T(S_\theta))]
    \\\quad&=\mathbb E_\theta[\mathbb E_\theta[h(S_\theta)\mid T(S_\theta)]Q(B\mid S_\theta)].
\end{align}
The choices $h(z)=1$ and $h(z)=z$ then yield
\begin{align}
    [(R\circ T)F_\theta](B)&=[QF_\theta](B)\\
    [(R\circ T)\dot F_\theta](B)&= \mathbb E_\theta[S_{\theta,T}Q(B\mid S_\theta)].
\end{align}
Let
\begin{equation}
    t_Q:=\frac{d(Q\dot F_\theta)}{d(QF_\theta)},
    \qquad
    t_{R\circ T}:=
    \frac{d((R\circ T)\dot F_\theta)}{d(QF_\theta)}.
\end{equation}
By \eqref{eq:private_score}, \eqref{eq:private_fi},
and the Cauchy--Schwarz inequality,
\begin{align}
    &\left|I_\theta(Q\mathcal P^{s_\theta})\nonumber
    -I_\theta((R\circ T)\mathcal P^{s_\theta})\right|
    \\\quad&=\left|\int(t_Q^2-t_{R\circ T}^2)\,d(QF_\theta)\right|
    \\\quad&=\left|\int(t_Q+t_{R\circ T})\,
    d\left[Q\dot F_\theta-(R\circ T)\dot F_\theta\right]\right|
    \\\quad&\leq
    \|t_Q+t_{R\circ T}\|_{L^2(QF_\theta)}
    \|S_\theta-S_{\theta,T}\|_{L^2(P_\theta)}
    \\\quad&\leq2\sqrt{I_\theta(\mathcal P)}\|S_\theta-S_{\theta,T}\|_{L^2(P_\theta)}.
\end{align}
Since $I_\theta((R\circ T)\mathcal P^{s_\theta}) \le V_{\epsilon,\theta}(T)$, the supremum over $Q$ yields \eqref{eq:finite_score_approximation_bound2}.

We now apply this bound to the parameter-independent quantizers $T_m$ in the proof of Theorem~\ref{thm:strr_optimality}.
Write their tail cells as $(-\infty,-a_m]$ and $(a_m,\infty)$, and let $\Delta_m$ denote the maximum width of the bounded cells, where $a_m\to\infty$ and $\Delta_m\to0$ as $m\to\infty$.
On each bounded cell, the conditional variance of the score is at most \(\Delta_m^2\), while on each tail cell, it is bounded by the conditional second moment. 
Hence,
\begin{equation}
\begin{aligned}
    &\|S_\theta-S_{\theta,T_m}\|_{L^2(P_\theta)}^2\\
    &\quad\le
    \Delta_m^2+
    \mathbb E_\theta\left[
        S_\theta^2\mathbbm{1}\{|S_\theta|\ge a_m\}
    \right]
    \to0,
\end{aligned}
\label{eq:score_grid_l2_convergence}
\end{equation}
where convergence follows from the square integrability of $S_\theta$.
Together, \eqref{eq:finite_score_approximation_bound2} and \eqref{eq:score_grid_l2_convergence} establish \eqref{eq:finite_score_value_convergence}.

\subsection{Proof of Theorem~\ref{thm:strr_binary_sufficiency}}
\label{app:proof_binary_sufficiency}

By Theorem~\ref{thm:strr_optimality}, it suffices to show that for any $K\geq 3$ and $\tau\in\mathcal T_K(F_\theta)$, there exists $\tau'\in\mathcal T_2(F_\theta)$ such that 
\begin{equation}
    I_{\epsilon,\theta}^\mathrm{STRR}(K,\tau)\leq I_{\epsilon,\theta}^\mathrm{STRR}(2,\tau').\label{eq:binary_suffice_objective}
\end{equation}
We first derive a model-dependent privacy range $0<\epsilon\le \ln(1+b_\theta)$ for binary sufficiency by comparing each STRR partition with $K\geq 3$ cells against the zero-threshold binary partition $\tau^{(0)}=(-\infty,0,\infty)$.
We then establish the universal guarantee for $0<\epsilon\leq \ln2$ through the same comparison with $(2,\tau^{(0)})$-STRR for $K\geq 4$ and a cell-merging argument for $K=3$.

Since $\mathbb E_\theta[S_\theta]=0$, the two cells of $\tau^{(0)}$ have probabilities $q_\theta$ and $1-q_\theta$ and score masses $-\mathbb E_\theta|S_\theta|/2$ and $\mathbb E_\theta|S_\theta|/2$.
For each cell $C$ of $\tau^{(0)}$, the Cauchy--Schwarz inequality gives
\begin{equation}
    \left(\int_C zF_\theta(dz)\right)^2\le F_\theta(C)\int_C z^2 F_\theta(dz),
\end{equation}
with equality if and only if $z$ is constant $F_\theta$-almost everywhere on $C$.
Thus, we have
\begin{align}
    I_\theta(\mathcal P)&=\int_\mathbb R z^2F_\theta(dz)
    \\&\geq \frac{(\mathbb E_\theta|S_\theta|)^2}{4q_\theta}+\frac{(\mathbb E_\theta|S_\theta|)^2}{4(1-q_\theta)}
    \\&=\frac{(\mathbb E_\theta|S_\theta|)^2}{4q_\theta(1-q_\theta)}.
\end{align}
Rearranging yields $r_\theta\leq 4q_\theta(1-q_\theta)$.
If $r_\theta=4q_\theta(1-q_\theta)$, the score distribution is supported on exactly two points.
Hence, binary STRR suffices for all $\epsilon>0$.
We therefore assume $r_\theta<4q_\theta(1-q_\theta)$.

By substituting the two cell probabilities and score masses into \eqref{eq:strr_fisher_information}, we have
\begin{equation}
    I_{\epsilon,\theta}^\mathrm{STRR}(2,\tau^{(0)}) = \frac{(e^\epsilon-1)^2(\mathbb E_\theta|S_\theta|)^2}{4[e^\epsilon+(e^\epsilon-1)^2q_\theta(1-q_\theta)]}.\label{eq:zero_STRR}
\end{equation}
Consider a $(K,\tau)$-STRR mechanism with $K\geq 3$, cell probabilities $\{p_j\}_{j=1}^K$, and score masses $\{d_j\}_{j=1}^K$.
Its private Fisher information satisfies
\begin{align}
    I_{\epsilon,\theta}^{\mathrm{STRR}}(K,\tau)&=\frac{(e^\epsilon-1)^2}{(K+e^\epsilon-1)}\sum_{j=1}^K \frac{d_j^2}{1+(e^\epsilon-1)p_j}
    \\&\le\frac{(e^\epsilon-1)^2(\mathbb E_\theta|S_\theta|)^2}{(K+e^\epsilon-1)[2+(e^\epsilon-1)r_\theta]}.\label{eq:STRR_FI_bound}
\end{align}
To verify \eqref{eq:STRR_FI_bound}, note that $\sum_j d_j^2\le (\mathbb E_\theta|S_\theta|)^2/2$ and $\sum_j d_j^2/p_j\le I_\theta(\mathcal P)$.
Let $f(x)=x/[1+(e^\epsilon-1)x]$ and $w_j=d_j^2/[p_j I_\theta(\mathcal P)]$ so that
\begin{equation}
    \sum_j w_j\le 1,
    \qquad
    \sum_j w_jp_j
    =\frac{\sum_j d_j^2}{I_\theta(\mathcal P)}
    \le \frac{r_\theta}{2}.
\end{equation}
Since $f$ is concave and $f(0)=0$, we may assign the remaining weight $1-\sum_j w_j$ to zero.
Jensen's inequality and the monotonicity of $f$ then give
\begin{align}
    \sum_j\frac{d_j^2}{1+(e^\epsilon-1)p_j}
    &= I_\theta(\mathcal P)\sum_j w_j f(p_j) \\
    &\le I_\theta(\mathcal P)f\left(\sum_j w_jp_j\right)
       \label{eq:binary_reward_jensen}\\
    &\le I_\theta(\mathcal P)f\left(\frac{r_\theta}{2}\right)
       \label{eq:binary_reward_monotonicity}\\
    &= \frac{(\mathbb E_\theta|S_\theta|)^2}
             {2+(e^\epsilon-1)r_\theta}, 
\end{align}
which proves \eqref{eq:STRR_FI_bound}.

From \eqref{eq:zero_STRR} and \eqref{eq:STRR_FI_bound}, we see that the $(2,\tau^{(0)})$-STRR dominates the $(K,\tau)$-STRR whenever
\begin{equation}
\begin{aligned}
    &4[e^\epsilon+(e^\epsilon-1)^2q_\theta(1-q_\theta)] \\
    &\quad\le (K+e^\epsilon-1)[2+(e^\epsilon-1)r_\theta].
\end{aligned}
\label{eq:binary_threshold_comparison}
\end{equation}
The right-hand side increases with $K$, so it suffices to verify this condition at $K=3$: \eqref{eq:binary_threshold_comparison} reduces to
\begin{equation}
    [4q_\theta(1-q_\theta)-r_\theta](e^\epsilon-1)^2+(2-3r_\theta)(e^\epsilon-1)-2\le0.
\end{equation}
By \eqref{eq:binary_cutoff_equation}, this inequality holds for $0<\epsilon\le\ln(1+b_\theta)$.

We now establish binary sufficiency for the model-independent bound $0<\epsilon\le\ln 2$.
For $K\ge4$, the same threshold at zero suffices.
Indeed, since $q_\theta(1-q_\theta)\leq 1/4$ and $r_\theta\geq 0$, we have
\begin{align}
    4[e^\epsilon+(e^\epsilon-1)^2q_\theta(1-q_\theta)]&\leq (e^\epsilon+1)^2
    \\&\leq 2(e^\epsilon+3)
    \\&\leq (K+e^\epsilon-1)[2+(e^\epsilon-1)r_\theta].
\end{align}

For $K=3$, fix a $(3,\tau)$-STRR mechanism with cell probabilities $\{p_j\}_{j=1}^3$ and score masses $\{d_j\}_{j=1}^3$.
Since the cell means are ordered, either $d_1,d_2\leq 0$ or $d_2,d_3\geq 0$.
Without loss of generality, suppose that $d_1,d_2\leq 0$.
We merge the first two cells to obtain a binary partition $\tau'$ with cell probabilities $(1-p_3, p_3)$ and score masses $(-d_3,d_3)$.
By \eqref{eq:strr_fisher_information} and $d_1^2+d_2^2\leq(d_1+d_2)^2\leq d_3^2$,
\begin{align}
    I_{\epsilon,\theta}^{\mathrm{STRR}}(2,\tau')
    &=
    \frac{(e^\epsilon-1)^2d_3^2}
         {[1+(e^\epsilon-1)p_3][1+(e^\epsilon-1)(1-p_3)]},
    \label{eq:binary_merged_information} \\
    I_{\epsilon,\theta}^{\mathrm{STRR}}(3,\tau)&=\frac{(e^\epsilon-1)^2}{(e^\epsilon+2)}\sum_{j=1}^3\frac{d_j^2}{1+(e^\epsilon-1)p_j}
    \\&\le\frac{(e^\epsilon-1)^2}{(e^\epsilon+2)}\left(\frac{d_3^2}{1+(e^\epsilon-1)p_3}+d_1^2+d_2^2 \right)
    \\&\le
    \frac{(e^\epsilon-1)^2d_3^2[2+(e^\epsilon-1)p_3]}
         {(e^\epsilon+2)[1+(e^\epsilon-1)p_3]}.
    \label{eq:ternary_information_bound}
\end{align}

From \eqref{eq:binary_merged_information} and \eqref{eq:ternary_information_bound}, it suffices to verify
\begin{equation}
    [2+(e^\epsilon-1)p_3][1+(e^\epsilon-1)(1-p_3)]
    \le e^\epsilon+2.\label{eq:binary_suffice_K=3}
\end{equation}
The two factors on the left sum to $e^\epsilon+2$, so their product is at most $(e^\epsilon+2)^2/4$ by the arithmetic--geometric mean inequality.
Since $\epsilon\le\ln 2$, this upper bound is at most $e^\epsilon+2$ and thus \eqref{eq:binary_suffice_K=3} holds.
Combining the two ranges proves \eqref{eq:binary_strr_sufficiency} for every $0<\epsilon\le\ln(1+\max\{1,b_\theta\})$.

\subsection{Proof of Proposition~\ref{prop:measurable_strr_selection}}
\label{app:proof_finite_grid_selection}

Fix $m$ and index the cells of each $T_{m,\eta}$ from left to right.
Equip the finite set $\mathfrak P_m$ of consecutive partitions of $[M_m]$ with a fixed ordering.
For each $\pi\in\mathfrak P_m$, let $L(\pi)$ be its number of blocks and let $B_{\pi,1},\ldots,B_{\pi,L(\pi)}$ be the corresponding blocks of cell indices in increasing order.
For every $\eta\in\Theta$, define
\begin{equation}
\begin{aligned}
    &Q_{m,\eta}^\pi(y\mid x)
    :=
    \\&\begin{cases}
        \displaystyle
        \frac{
            1+(e^\epsilon-1)
            \mathbbm{1}\{T_{m,\eta}(s_\eta(x))\in B_{\pi,y}\}
        }{
            L(\pi)+e^\epsilon-1
        },
        & y\in[L(\pi)],\\
        0,
        & y\in[M_m]\setminus[L(\pi)].
    \end{cases}
\end{aligned}
\end{equation}
Each $Q_{m,\eta}^\pi$ satisfies $\epsilon$-LDP, and the joint measurability of the score and the quantizer implies that $(\eta,x)\mapsto Q_{m,\eta}^\pi(y\mid x)$ is measurable for every $y\in[M_m]$.
By Assumption~\ref{ass:parameterwise_score_regularity}, the block probabilities and score masses are measurable in $\eta$.
Hence, \eqref{eq:strr_fisher_information} implies that the Fisher information of each candidate is measurable in $\eta$.
Among partitions whose blocks all have positive probability, choose the first maximizer of $I_\eta(Q_{m,\eta}^\pi\mathcal P)$ and denote the corresponding mechanism by $Q_{m,\eta}$.
Since $\mathfrak P_m$ is finite and the one-block partition is always feasible, this selection is well-defined and measurable.
Each block corresponds to an interval whose endpoints are grid boundaries.
The selected mechanism therefore has the required STRR structure, and~\eqref{eq:finite_strr_optimality} gives~\eqref{eq:finite_grid_exact_optimality}.

To establish \eqref{eq:strr_selection_stability}, we apply the triangle inequality to obtain
\begin{equation}
\begin{aligned}
    &\left|I_{\theta'}(Q_{m,\eta}\mathcal P)
    -I_{\epsilon,\theta}^*(\mathcal P)\right|\\
    &\quad\le
    \underbrace{\left|I_{\theta'}(Q_{m,\eta}\mathcal P)
    -I_\eta(Q_{m,\eta}\mathcal P)\right|}_{\mathrm{(a)}}\\
    &\qquad+
    \underbrace{\left|I_\eta(Q_{m,\eta}\mathcal P)
    -I_{\epsilon,\eta}^*(\mathcal P)\right|}_{\mathrm{(b)}}\\
    &\qquad+
    \underbrace{\left|I_{\epsilon,\eta}^*(\mathcal P)
    -I_{\epsilon,\theta}^*(\mathcal P)\right|}_{\mathrm{(c)}}.
\end{aligned}
\label{eq:stability_decomposition}
\end{equation}
It therefore suffices to show that each term on the right-hand side converges to zero as $m\to\infty$ and $(\eta,\theta')\to(\theta,\theta)$ jointly.
We first consider (a) and (c).
By Steinberger~\cite[Lemma~4.10]{steinberger2024efficiency}, we have
\begin{equation}
    \sup_{Q\in\mathcal Q_\epsilon(\mathcal X)}
    \left|I_{\theta'}(Q\mathcal P)-I_\theta(Q\mathcal P)\right|
    \to 0
    \qquad\text{as }\theta'\to\theta.
    \label{eq:private_fi_continuity}
\end{equation}
It follows that
\begin{equation}
\begin{aligned}
    \mathrm{(a)}
    &\leq \sup_{Q\in\mathcal Q_\epsilon(\mathcal X)}
    \left|I_{\theta'}(Q\mathcal P)-I_\theta(Q\mathcal P)\right|\\
    &\quad+\sup_{Q\in\mathcal Q_\epsilon(\mathcal X)}
    \left|I_\eta(Q\mathcal P)-I_\theta(Q\mathcal P)\right|\to 0,
\end{aligned}
\end{equation}
and
\begin{align}
    (c)&=\left|\sup_{Q\in\mathcal Q_\epsilon(\mathcal X)}I_{\eta}(Q\mathcal P)-\sup_{Q\in\mathcal Q_\epsilon(\mathcal X)}I_{\theta}(Q\mathcal P) \right|
    \\&\leq \sup_{Q\in\mathcal Q_{\epsilon}(\mathcal X)}|I_{\eta}(Q\mathcal P)-I_{\theta}(Q\mathcal P)|\to 0.
\end{align}

It remains to show that (b) converges to zero.
By \eqref{eq:finite_grid_exact_optimality} and \eqref{eq:finite_score_approximation_bound2}, we have
\begin{align}
    \mathrm{(b)}&=I_{\epsilon,\eta}^*(\mathcal P)-V_{\epsilon,\eta}(T_{m,\eta})
    \\&\leq 2\sqrt{I_\eta(\mathcal P)}\|S_\eta-S_{\eta,T_{m,\eta}}\|_{L^2(P_\eta)}.
\end{align}
Since $I_\eta(\mathcal P)\to I_\theta(\mathcal P)<\infty$ by Assumption~\ref{ass:parameterwise_score_regularity}, \eqref{eq:joint_quantization_consistency} implies that (b) also converges to zero.
Thus, \eqref{eq:stability_decomposition} proves \eqref{eq:strr_selection_stability} for any measurable choice of exact finite-grid STRR optimizers.

Finally, consider the parameter-independent quantizers $T_m$ in the proof of Theorem~\ref{thm:strr_optimality}.
Assumptions~\ref{ass:dqm} and~\ref{ass:parameterwise_score_regularity} imply that $P_\eta\to P_\theta$ in total variation and $s_\eta\to s_\theta$ in $P_\theta$-probability, so $F_\eta$ converges weakly to $F_\theta$.
Since the second moments of the score distributions also converge by Assumption~\ref{ass:parameterwise_score_regularity}, the squared scores are uniformly integrable along every sequence $\eta_k\to\theta$.
The bound in~\eqref{eq:score_grid_l2_convergence} at $\eta$ then yields~\eqref{eq:joint_quantization_consistency} with $T_{m,\eta}=T_m$.

\section{Proofs of Corollaries}
\subsection{Proof of Corollary~\ref{cor:strr_attainment}}
\label{app:proof_strr_attainment}
Suppose first that $F_\theta$ has finite support.
Choose a finite interval quantizer $T$ whose cells each contain exactly one support point.
Then $S_{\theta,T}=S_\theta$ almost surely, so \eqref{eq:finite_score_approximation_bound2} gives
\begin{equation}
    V_{\epsilon,\theta}(T)
    =
    I_{\epsilon,\theta}^*(\mathcal P).
\end{equation}
The finite-grid characterization in \eqref{eq:finite_strr_optimality} then yields \eqref{eq:strr_attainment}.

Now suppose that $F_\theta$ is atomless.
For each $K\in\mathbb N$, extend the domain of the threshold vector in \eqref{eq:strr_fisher_information} to
\begin{equation}
    -\infty=\tau_0\le\tau_1\le\cdots\le\tau_K=\infty,
    \qquad \tau_j\in \overline{\mathbb R},
\end{equation}
where $\overline{\mathbb R}:=\mathbb R\cup\{-\infty,\infty\}$.
Since both $F_\theta$ and the finite signed measure $\dot F_\theta$ are atomless, the expression on the right-hand side of \eqref{eq:strr_fisher_information} is continuous on this compact threshold domain.
It therefore attains a maximum, which we denote by
\begin{equation}
\begin{aligned}
    A_K
    &:=
    \max_{-\infty=\tau_0\le\cdots\le\tau_K=\infty}
    \frac{(e^\epsilon-1)^2}{K+e^\epsilon-1}
    \\
    &\qquad\qquad\times
    \sum_{j=1}^K
    \frac{d_j(\tau)^2}
         {1+(e^\epsilon-1)p_j(\tau)}.
\end{aligned}
\end{equation}
Since the Cauchy--Schwarz inequality on each cell gives $\sum_j d_j(\tau)^2\le I_\theta(\mathcal P)$, we have
\begin{equation}
    0\le A_K\leq
    \frac{(e^\epsilon-1)^2}{K+e^\epsilon-1}
    I_\theta(\mathcal P)
    \to 0,
\end{equation}
as $K\to \infty$.
Hence, the sequence $\{A_K\}_{K\in\mathbb N}$ attains its supremum.
Let $K^*$ be the smallest maximizer and let $\tau^*$ be a threshold vector that attains $A_{K^*}$.
The minimality of $K^*$ implies that $\tau^*\in\mathcal T_{K^*}(F_\theta)$, since the removal of a null cell would leave the sum unchanged and decrease the denominator $K^*+e^\epsilon-1$.
By Theorem~\ref{thm:strr_optimality} and the definition of $A_K$, we have
\begin{align}
    I_{\epsilon,\theta}^*(\mathcal P)\le \sup_K A_K=A_{K^*}&=I_{\epsilon,\theta}^\mathrm{STRR}(K^*,\tau^*)
    \\&\leq I_{\epsilon,\theta}^*(\mathcal P),
\end{align}
which proves \eqref{eq:strr_attainment}.

\subsection{Proof of Corollary~\ref{cor:two_stage_strr}}
\label{app:proof_two_stage_strr}
Fix $h\in\mathbb R$, and write
\begin{equation}
    J_n:=I_{\theta+h/\sqrt{n}}\left(Q_{m_n,\widetilde\theta_{n_1}}\mathcal P\right).
\end{equation}
Since $m_n\to\infty$, $\theta+h/\sqrt{n}\to\theta$, and $\widetilde\theta_{n_1}\xrightarrow{P}\theta$, the joint convergence in \eqref{eq:strr_selection_stability} implies
\begin{equation}
    J_n\xrightarrow{P}I_{\epsilon,\theta}^*(\mathcal P),
\end{equation}
which proves \eqref{eq:random_strr_information_convergence}.

Moreover, $n_2/n\to 1$ and $I_{\epsilon,\theta}^*(\mathcal P)>0$, so
\begin{equation}
    \Pr(J_n>0)\to1, \qquad \sqrt{(n_2/n)J_n}\xrightarrow{P}\sqrt{I_{\epsilon,\theta}^*(\mathcal P)}.
\end{equation}
On the event $\{J_n>0\}$,
\begin{equation}
    \sqrt n\left(
        \widehat\theta_n-\theta-\frac{h}{\sqrt n}
    \right)
    =
    \frac{
        \sqrt{n_2J_n}\left(
            \widehat\theta_n-\theta-\frac{h}{\sqrt n}
        \right)
    }{
        \sqrt{(n_2/n)J_n}
    }.
\end{equation}
Equation~\eqref{eq:selected_experiment_efficiency} and Slutsky's theorem therefore yield \eqref{eq:two_stage_strr_efficiency}.
Since the limiting law is independent of $h$ and coincides with~\eqref{eq:private_efficiency_limit}, the two-stage procedure is asymptotically efficient at $\theta$.

\section{Proof of Proposition~\ref{prop:grid_approximation_guarantee}}
\label{app:grid_approximation_guarantee}

Fix the score grid $T_\gamma$.
By Theorem~\ref{thm:strr_optimality}, it suffices to show that
\begin{equation}
    I_{\epsilon,\theta}^{\mathrm{STRR}}(K,\tau)
    -V_{\epsilon,\theta}(T_\gamma)
    \le\Delta_{\epsilon,\theta}(\gamma)
    \label{eq:strr_grid_gap}
\end{equation}
for every $K\ge2$ and $\tau\in\mathcal T_K(F_\theta)$.
Fix such a $(K,\tau)$-STRR mechanism $Q=\overline Q_{K,\tau}$ and let $Y$ denote its output.
We construct a mechanism on $T_\gamma$ based on the output scores of $Q$ and compare the private Fisher information of the two mechanisms.
For $y\in[K]$, define
\begin{equation}
    t_y:=\mathbb E_{\theta,Q}[S_\theta\mid Y=y],
    \qquad
    \ell_y(z):=2t_yz-t_y^2,
\end{equation}
and let $g(z):=\max_{y\in[K]}\ell_y(z)$.

Since $\mathbb E_\theta[S_\theta]=0$ and $\mathbb E_{\theta,Q}[t_YS_\theta]=\mathbb E_{\theta,Q}[t_Y^2]$, the private Fisher information of $Q$ can be bounded as
\begin{align}
    I_{\epsilon,\theta}^{\mathrm{STRR}}(K,\tau)&=\mathbb E_{\theta,Q}[t_Y^2]
    \\&=\mathbb E_{\theta,Q}[\ell_Y(S_\theta)]\\
    &=\frac{(e^\epsilon-1)
    \mathbb E_\theta[\ell_{T_\tau(S_\theta)}(S_\theta)]
    -\sum_{y=1}^Kt_y^2}{K+e^\epsilon-1}\\
    &\le\frac{(e^\epsilon-1)
    \mathbb E_\theta[g(S_\theta)]
    -\sum_{y=1}^Kt_y^2}{K+e^\epsilon-1}.\label{eq:strr_information_upper_bound}
\end{align}

For each cell $C_j$ of $T_\gamma$, choose
\begin{equation}
    a_j\in\argmax_{y\in[K]}\ell_y\left(\frac{d_j}{p_j}\right).
\end{equation}
Let $Z$ denote the output of $K$-ary randomized response to $a_j$ when $S_\theta\in C_j$.
Since this mechanism is feasible on $T_\gamma$ and each $\ell_y$ is affine with $\ell_y(x)\le x^2$, we have
\begin{align}
    V_{\epsilon,\theta}(T_\gamma)&\ge\mathbb E_\theta[\mathbb E_\theta[S_\theta\mid Z]^2]
    \\&\ge\mathbb E_\theta[\ell_Z(S_\theta)]
    \\&=\frac{(e^\epsilon-1)\sum_{j=1}^Mp_j\ell_{a_j}(d_j/p_j)-\sum_{y=1}^Kt_y^2}{K+e^\epsilon-1}
    \\&=\frac{(e^\epsilon-1)\mathbb E_\theta[g(S_{\theta,T_\gamma})]-\sum_{y=1}^Kt_y^2}{K+e^\epsilon-1}.\label{eq:grid_information_lower_bound}
\end{align}

From \eqref{eq:strr_information_upper_bound} and \eqref{eq:grid_information_lower_bound}, we obtain
\begin{equation}
    I_{\epsilon,\theta}^{\mathrm{STRR}}(K,\tau)-V_{\epsilon,\theta}(T_\gamma)\le\frac{e^\epsilon-1}{K+e^\epsilon-1}\mathbb E_\theta[g(S_\theta)-g(S_{\theta,T_\gamma})].\label{eq:grid_score_comparison}
\end{equation}

Since $(e^\epsilon-1)/(K+e^\epsilon-1)\le\tanh(\epsilon/2)$ for $K\ge2$, it remains to bound the expectation in \eqref{eq:grid_score_comparison} uniformly over all STRR mechanisms.
The output scores $t_1,\dots,t_K$ determine both the slopes and the breakpoints of the piecewise affine function $g$.
We therefore first establish that all output scores lie in the common interval $[b_-,b_+]$.
Let $q_0:=(e^\epsilon+1)/[2(K+e^\epsilon-1)]$.
By the definition of $Q$, we have
\begin{equation}
    \left|\frac{Q(y\mid z)}{q_0}-1\right|
    =\tanh(\epsilon/2).
\end{equation}
Since $\mathbb E_\theta[S_\theta]=0$ and $\mathbb E_\theta[(S_\theta-t_y)Q(y\mid S_\theta)]=0$, it follows that
\begin{align}
    |t_y|
    &=\left|\mathbb E_\theta\left[
        (S_\theta-t_y)
        \left(\frac{Q(y\mid S_\theta)}{q_0}-1\right)
    \right]\right|\\
    &\le\tanh(\epsilon/2)\mathbb E_\theta|S_\theta-t_y|.
\end{align}

The function $b\mapsto |b|-\tanh(\epsilon/2)\mathbb E_\theta|S_\theta-b|$ is therefore nonpositive at every $t_y$ and strictly negative
at zero because $I_\theta(\mathcal P)>0$.
Since $b\mapsto\mathbb E_\theta|S_\theta-b|$ is $1$-Lipschitz and $\tanh(\epsilon/2)<1$, the former function increases strictly to infinity as $b$ moves away from zero in either direction.
Hence, \eqref{eq:private_score_range} has exactly two solutions $b_-<0<b_+$, and $t_y\in[b_-,b_+]$ for every $y\in[K]$.

We now express the expectation in \eqref{eq:grid_score_comparison} in terms of the changes in slope of $g$.
Relabel the outputs so that $t_1\le\cdots\le t_K$.
Since $g(z)=z^2-\min_{y\in[K]}(z-t_y)^2$, for each $y\in[K-1]$ with $t_y<t_{y+1}$, the slope of $g$ increases from $2t_y$ to $2t_{y+1}$ at $(t_y+t_{y+1})/2$.
Hence,
\begin{equation}
\begin{aligned}
    g(z)
    &=2t_1z-t_1^2\\
    &\quad+2\sum_{y=1}^{K-1}(t_{y+1}-t_y)
    \left(z-\frac{t_y+t_{y+1}}{2}\right)_+.
\end{aligned}
\end{equation}

Since $S_\theta$ and $S_{\theta,T_\gamma}$ have the same mean, the affine term does not contribute to the expectation in \eqref{eq:grid_score_comparison}.
For $u\in\mathbb R$, define
\begin{align}
    D_\gamma(u)
    &:=\mathbb E_\theta[
    (S_\theta-u)_+-(S_{\theta,T_\gamma}-u)_+].\label{eq:hinge_gap}
\end{align}
Conditional Jensen's inequality gives $D_\gamma(u)\ge0$.
Since every midpoint lies in $[b_-,b_+]$, we obtain
\begin{align}
    \mathbb E_\theta[
        g(S_\theta)-g(S_{\theta,T_\gamma})]&=
    2\sum_{y=1}^{K-1}(t_{y+1}-t_y)
    D_\gamma\left(\frac{t_y+t_{y+1}}{2}\right)\\
    &\le
    2(t_K-t_1)\max_{u\in[b_-,b_+]}D_\gamma(u)\\
    &\le
    2(b_+-b_-)\max_{u\in[b_-,b_+]}D_\gamma(u).\label{eq:expectation_bd}
\end{align}
Equations~\eqref{eq:grid_score_comparison} and \eqref{eq:expectation_bd} together yield \eqref{eq:strr_grid_gap}.
Theorem~\ref{thm:strr_optimality} and $V_{\epsilon,\theta}(T_\gamma)\le I_{\epsilon,\theta}^*(\mathcal P)\le I_\theta(\mathcal P)$ then give \eqref{eq:certified_grid_gap}.

On each subinterval of $[b_-,b_+]$ determined by the cell means, the first term in \eqref{eq:hinge_gap} is convex and the second is affine.
Hence, $D_\gamma$ attains its maximum on each such subinterval at an endpoint.
The bound in \eqref{eq:grid_error_bound} is therefore computable from finitely many evaluations of $D_\gamma$.
Finally, the $1$-Lipschitz property of $x\mapsto x_+$ gives
\begin{equation}
    0\le D_\gamma(u)\le\|S_\theta-S_{\theta,T_\gamma}\|_{L^2(P_\theta)}
\end{equation}
uniformly in $u$, which proves the stated convergence of $\Delta_{\epsilon,\theta}(\gamma)$.

\section{Estimator Verification}
\label{app:estimator_verification}

We demonstrate that the two-stage procedure in Section~\ref{subsec:two_stage_estimation} satisfies the conditions of Corollary~\ref{cor:two_stage_strr} for $M=M_n\to\infty$ in both models.
For fixed $M\ge2$, we also show that the asymptotic precision equals the finite-grid optimum $V_{\epsilon,\theta}(T_{\gamma_{M,\theta}})$.

Fix $\epsilon>0$ and $\theta\in\Theta$, and let $n_1\to\infty$, $n_1/n\to0$, and $n_2=n-n_1$.
For each fixed $h\in\mathbb R$, set $\theta_n=\theta+h/\sqrt n$.
All probability statements and stochastic limits below are under the release law $R_{n,\theta_n}$.

\paragraph{Verification of model regularity}
Both models satisfy Assumptions~\ref{ass:dqm} and~\ref{ass:parameterwise_score_regularity}.
Indeed, the densities and scores are jointly measurable and continuous in the parameter by their explicit formulas in Section~\ref{subsec:numerical_models}.
On each compact parameter interval, $s_{\theta'}\sqrt{p_{\theta'}}$ admits a square-integrable envelope.
Dominated convergence therefore gives the required $L^2(\mu)$ continuity, and the identity $\partial_{\theta'}\sqrt{p_{\theta'}}=s_{\theta'}\sqrt{p_{\theta'}}/2$ yields DQM by the fundamental theorem of calculus.

\paragraph{Consistency of the preliminary estimator}
We first establish~\eqref{eq:preliminary_local_consistency} and derive two properties of $W_n$ needed for the analysis of the second-stage estimator.
For all sufficiently large $n$, $B_{n_1}$ contains a fixed neighborhood of $\theta$ and hence $\theta_n$.
Since $q_\epsilon(\widetilde\theta_{n_1})$ is the projection of $\bar Y_{n_1}$ onto $q_\epsilon(B_{n_1})$, we have
\begin{align}
    |q_\epsilon(\widetilde\theta_{n_1})
    -q_\epsilon(\theta_n)|
    &\le |\bar Y_{n_1}-q_\epsilon(\theta_n)|\\
    &=O_P(n_1^{-1/2}),\label{eq:pilot_probability_error}
\end{align}
where the last equality follows from Chebyshev's inequality.
Since $q_\epsilon$ is continuous and strictly increasing in both models, the continuity of its inverse gives $\widetilde\theta_{n_1}\xrightarrow{P}\theta$.

\paragraph{Second-stage Fisher information}
Let $Q=Q_{M,\widetilde\theta_{n_1}}$ be the selected mechanism and set $J_n:=I_{\theta_n}(Q\mathcal P)$.
We show that
\begin{equation}
    J_n\xrightarrow{P}J:=
    \begin{cases}
        I_{\epsilon,\theta}^{*}(\mathcal P),
            & M=M_n\to\infty,\\
        V_{\epsilon,\theta}(T_{\gamma_{M,\theta}}),
            & M\ge2\text{ fixed}.
    \end{cases}
    \label{eq:experimental_fi_convergence}
\end{equation}
Clearly, $J>0$ in both cases.

For $M=M_n\to\infty$, we verify that the equal-probability quantizers satisfy the conditions of Proposition~\ref{prop:measurable_strr_selection}.
Their joint measurability follows from Assumption~\ref{ass:parameterwise_score_regularity}.

Let $g_\eta$ denote the quantile function of $F_\eta$, defined for $u\in(0,1)$ by
\begin{equation}
    g_\eta(u):=\inf\{t\in\mathbb R:F_\eta((-\infty,t])\geq u\}.
\end{equation}
For $U\sim\mathrm{Unif}(0,1)$ and every $\eta\in\Theta$, the equal-probability grid satisfies
\begin{equation}
    (S_\eta,T_{\gamma_{M,\eta}}(S_\eta))
    \overset{d}{=}(g_\eta(U),\lceil MU\rceil).
\end{equation}
Since the conditional mean minimizes the mean squared error among all functions of $\lceil MU\rceil$, we have
\begin{align}
    &\|S_\eta-S_{\eta,T_{\gamma_{M,\eta}}}\|_{L^2(P_\eta)}\nonumber\\
    &\quad=\|g_\eta(U)-\mathbb E[g_\eta(U)\mid\lceil MU\rceil]\|_2\\
    &\quad\leq\|g_\eta(U)-\mathbb E[g_\theta(U)\mid\lceil MU\rceil]\|_2\\
    &\quad\leq\|g_\eta(U)-g_\theta(U)\|_2
    +\|S_\theta-S_{\theta,T_{\gamma_{M,\theta}}}\|_{L^2(P_\theta)}.
    \label{eq:equal_prob_bound}
\end{align}
By the weak convergence and convergence of second moments established in Appendix~\ref{app:proof_finite_grid_selection}, $g_\eta\to g_\theta$ in $L^2(0,1)$ as $\eta\to\theta$.
Hence, the first term on the right-hand side of~\eqref{eq:equal_prob_bound} vanishes as $\eta\to\theta$, and the second term vanishes as $M\to\infty$ by Section~\ref{subsec:numerical_models}.
Thus, \eqref{eq:joint_quantization_consistency} holds, and Corollary~\ref{cor:two_stage_strr} gives the first limit in~\eqref{eq:experimental_fi_convergence}.

For fixed $M\ge2$, each cell has probability $1/M$, and the score mass of cell $j$ is $\mathbb E[g_\eta(U)\mathbbm{1}\{\lceil MU\rceil=j\}]$, which is continuous in $\eta$ by the $L^2$ convergence above.
By~\eqref{eq:strr_fisher_information}, the Fisher information for each fixed partition of the $M$ cells into consecutive blocks is continuous in $\eta$.
The finite-grid optimum $V_{\epsilon,\eta}(T_{\gamma_{M,\eta}})$ is therefore continuous in $\eta$ because there are only finitely many such partitions.
Since $\theta_n\to\theta$ and $\widetilde\theta_{n_1}\xrightarrow{P}\theta$, \eqref{eq:private_fi_continuity} and~\eqref{eq:finite_grid_exact_optimality} give
\begin{align}
    J_n
    &=I_{\widetilde\theta_{n_1}}(Q\mathcal P)+o_P(1)\\
    &=V_{\epsilon,\widetilde\theta_{n_1}}
    (T_{\gamma_{M,\widetilde\theta_{n_1}}})+o_P(1)\\
    &\xrightarrow{P}V_{\epsilon,\theta}(T_{\gamma_{M,\theta}}).
\end{align}

\paragraph{Asymptotic normality of the second-stage estimator}
We finally verify~\eqref{eq:selected_experiment_efficiency} for the conditional MLE.
Let $\ell_2$ denote the total conditional log-likelihood of the second-stage releases.
In both models, the first three parameter derivatives of the density admit integrable envelopes on compact parameter intervals.
As in~\cite[proof of Theorem~4.12]{steinberger2024efficiency}, $\epsilon$-LDP implies that the first three derivatives of the log-likelihood for a single release are bounded in a neighborhood of $\theta$ by a constant independent of $Q$ and the active output.
Since $J_n\xrightarrow{P}J>0$ by~\eqref{eq:experimental_fi_convergence}, the same conditional likelihood argument yields
\begin{equation}
    \frac{\ell_2'(\theta_n)}{\sqrt{n_2}}
    \xrightarrow{d}\mathcal N(0,J),
    \qquad
    -\frac{\ell_2''(\theta_n)}{n_2}
    \xrightarrow{P}J.
    \label{eq:conditional_likelihood_limits}
\end{equation}

It remains to show that the maximizer lies in the interior of $W_n$ with probability tending to one.
By the definition of $W_n$, \eqref{eq:pilot_probability_error}, and the continuity of $q_\epsilon^{-1}$, we have
$\sup_{\theta'\in W_n}|\theta'-\theta_n|=o_P(1)$.
The uniform third-derivative bound therefore extends the second convergence in~\eqref{eq:conditional_likelihood_limits} uniformly over $W_n$, i.e.,
\begin{equation}
    \sup_{\theta'\in W_n}
    \left|-\frac{\ell_2''(\theta')}{n_2}-J\right|
    =o_P(1).
    \label{eq:uniform_curvature}
\end{equation}

Consider the two points $\theta_n\pm n_1^{-1/2}$.
Since $q_\epsilon$ is continuously differentiable near $\theta$, it follows from~\eqref{eq:pilot_probability_error} that
\begin{equation}
    |q_\epsilon(\theta_n\pm n_1^{-1/2})
    -q_\epsilon(\widetilde\theta_{n_1})|
    =O_P(n_1^{-1/2}).
\end{equation}
As $n_1^{-1/2}=o(\sqrt{\ln n_1/n_1})$, both points belong to $W_n$ with probability tending to one.
The mean value theorem, together with~\eqref{eq:conditional_likelihood_limits},~\eqref{eq:uniform_curvature}, and $n_1/n_2\to0$, then yields
\begin{equation}
    \frac{\sqrt{n_1}}{n_2}
    \ell_2'(\theta_n\pm n_1^{-1/2})
    \xrightarrow{P}\mp J.
\end{equation}
Since $J>0$, with probability tending to one, $\ell_2$ is strictly concave on $W_n$ and its derivative changes sign between the two points.
On this event, the unique maximizer lies in the interior of $W_n$ and satisfies $\ell_2'(\widehat\theta_n)=0$.

A Taylor expansion of $\ell_2'$ around $\theta_n$ and~\eqref{eq:uniform_curvature} give
\begin{equation}
    \sqrt{n_2}(\widehat\theta_n-\theta_n)
    =
    \frac{\ell_2'(\theta_n)}{J\sqrt{n_2}}+o_P(1)
    \xrightarrow{d}\mathcal N(0,J^{-1}).
\end{equation}
This establishes~\eqref{eq:selected_experiment_efficiency} by~\eqref{eq:experimental_fi_convergence} and Slutsky's theorem.

\end{document}